\documentclass[a4paper,11pt,openany]{article}
\usepackage{pst-3d}
\usepackage{pst-3dplot}
\usepackage{etex}
\usepackage[utf8]{inputenc}
\usepackage[english]{babel}
\usepackage{amsmath,amssymb,amsthm,mathrsfs,amsfonts,dsfont}
\usepackage{graphicx}
\usepackage[footnotesize, skip=0pt]{caption}
\usepackage{epigraph}
\usepackage{indentfirst}
\usepackage{booktabs}
\usepackage{fancyhdr}
\usepackage{vmargin}
\usepackage{feynmf}
\usepackage{yfonts}
\usepackage{lscape}
\usepackage{subfig}
\usepackage{textcomp}
\usepackage{pstricks}
\usepackage[metapost]{mfpic}
\usepackage{fancybox}
\usepackage[verbose]{wrapfig}
\usepackage{pifont}
\usepackage{keystroke}
\usepackage[title]{appendix}
\usepackage{enumitem}
\usepackage{dyntree}
\usepackage{array}
\usepackage{colortbl}
\usepackage{alltt}
\usepackage{boxedminipage}
\usepackage{tikz}
\usepackage{calc}
\usepackage{subfloat}
\usepackage{multirow}
\usepackage{hhline}

\usepackage{cmll}
\usepackage{multicol}
\definecolor{color1}{RGB}{204,0,51}
\definecolor{color2}{RGB}{159,182,205}
\usepackage[open,openlevel=3]{bookmark}

\usepackage{verbatim}
\usepackage[vcentermath]{youngtab}
\usepackage{young}
\usepackage{pst-grad} 
\usepackage{pst-plot} 
\usepackage{transparent}
\usepackage{color,soul}
\usepackage{cancel}
\usepackage{bm}
\usepackage{pifont}
\usepackage{placeins}
\usepackage{mathtools}
\usepackage{rotating}
\usepackage[refpage]{nomencl}
\usepackage{hhline}
\usepackage{marginnote}
\usepackage{upgreek}
\usepackage{stackengine}
\usepackage{setspace}
\usepackage{ytableau}
\usepackage{listings}  
\usepackage{calligra}
\usepackage{hyperref}
\usepackage{cleveref}
\usepackage{afterpage}
\usepackage{makecell}
\usepackage{accents}
\usepackage{breqn}
\usepackage{environ}
\usepackage{empheq}
\usepackage{bm}
\usepackage{csquotes}
\usepackage{bbding}
\usepackage{titlesec}
\usepackage{tabularx}
\usepackage{cite}
\usepackage[shortcuts]{extdash}

\newcommand{\R}{{\rm R}}

\newcommand{\RicNR}{\accentset{(nr)}{\rm R}}

\newcommand{\Ct}{\accentset{(nr)}{\nabla}(t)}

\newcommand{\Ch}{\accentset{(nr)}{\nabla}(h)}

\newcommand{\nablaNR}{\accentset{(nr)}{\nabla}}
\newcommand{\GammaNR}{\accentset{(nr)}{\Gamma}}
\newcommand{\nablaNRr}[1]{\accentset{(nr)}{\nabla}(r_{(#1)})}

\newcommand{\detE}{\mathbf{e}}

\newcommand{\dil}{\lambda_{D}}

\newcommand{\cc}[1]{\textcolor{purple}{c^{#1}}}
\definecolor{ccolor}{RGB}{255, 95, 31}
\definecolor{ccolor1}{RGB}{255,0,0}

\definecolor{cdolor}{RGB}{255, 0, 0}

\allowdisplaybreaks
\lstdefinestyle{customc}{
  belowcaptionskip=1\baselineskip,
  breaklines=true,
  frame=L,
  xleftmargin=\parindent,
  language=C,
  showstringspaces=false,
  basicstyle=\footnotesize\ttfamily,
  keywordstyle=\bfseries\color{green!40!black},
  commentstyle=\itshape\color{purple!40!black},
  identifierstyle=\color{blue},
  stringstyle=\color{red217!80!black},
}

\lstdefinestyle{customasm}{
  belowcaptionskip=1\baselineskip,
  frame=L,
  xleftmargin=\parindent,
  language=[x86masm]Assembler,
  basicstyle=\footnotesize\ttfamily,
  commentstyle=\itshape\color{purple!40!black},
}

\sethlcolor{yellow}
\definecolor{red217}{RGB}{217,0,0}
\definecolor{boh}{RGB}{79,47,79}

\hypersetup{
    pdfborder={0 0 0},
}

\hypersetup{
    bookmarks=false,         
    unicode=false,          
    pdftoolbar=true,        
    pdfmenubar=true,        
    pdffitwindow=false,     
    pdfstartview={FitH},    
    pdftitle={Non-Relativistic Democratic Type II Gravity Theories},    
    pdfauthor={Jose J. Fernandez-Melgarejo, Giacomo Giorgi, Luca Romano and Elena Simon-Felix},     
    pdfsubject={},   
    pdfnewwindow=true,      
    colorlinks=false,       
    linkcolor=red,          
    citecolor=red,        
    filecolor=red,      
    urlcolor=red           
    linkbordercolor={red},
    citebordercolor={red},
    urlbordercolor={red},
    bookmarksopen={true}
}

\usepackage{listings} 

\makeatletter

\newcommand{\Rmnum}[1]{\expandafter\@slowromancap\romannumeral #1@}
\makeatother

\theoremstyle{definition}

\theoremstyle{remark}

\theoremstyle{proposition}

\usepackage{alphalph}

\makeatletter
\newalphalph{\aalphalph}[mult]{\alphalph@alph}{26}
\newcommand{\alphalphval}[1]{%
  \@ifundefined{c@#1}{
    \aalphalph{#1}
  }{%
    \aalphalph{\value{#1}}
  }
}
\makeatother

\usepackage{color}

\def\chapterautorefname~#1\null{Chap.~(#1)\null}
\def\sectionautorefname~#1\null{Sec.~(#1)\null}
\def\subsectionautorefname~#1\null{sub--Sec.~(#1)\null}
\def\figureautorefname~#1\null{Fig.~(#1)\null}
\def\tableautorefname~#1\null{Tab.~(#1)\null}
\def\equationautorefname~#1\null{eq.~(#1)\null}

\def\equationautorefname~#1\null{eq.~(#1)\null}

\DeclareMathAlphabet\mathbfcal{OMS}{cmsy}{b}{n}

\title{\bf Non-Relativistic Democratic\\ Type II Gravity Theories}

\newcommand{\myalphfoot}
{
\renewcommand{\thefootnote}{\alph{footnote}}
}

\author{
\myalphfoot
{\bf\large Jos\'e J. Fern\'andez Melgarejo \orcidlink{}$^{~1}$}\footnotemark[1] ,
\setcounter{footnote}{0}
\renewcommand{\thefootnote}{\arabic{footnote}}
\myalphfoot
{\bf\large Giacomo~Giorgi\,\,\orcidlink{0000-0002-6608-1099}$^{~2}$}\footnotemark[2]\,\, ,
\setcounter{footnote}{0}
\renewcommand{\thefootnote}{\arabic{footnote}}
\\[4pt]
\myalphfoot
{\bf\large Luca~Romano\, \orcidlink{0000-0001-9033-1345}$^{~1}$}\footnotemark[3]\,\,\, \,  \bf and \setcounter{footnote}{0}\renewcommand{\thefootnote}{\arabic{footnote}}
\myalphfoot
{\bf\large Elena~Simón~Félix\,\,\orcidlink{0009-0002-9747-997X}$^{~1}$}\footnotemark[4]\,\,
\setcounter{footnote}{0}
\renewcommand{\thefootnote}{\arabic{footnote}}
}

\renewcommand*{\thefootnote}{\alph{footnote}}
\footnotetext[1]{Email: {\tt melgarejo@at@um.es}}
\footnotetext[2]{Email: {\tt giacomo.giorgi@um.es}}
\footnotetext[3]{Email: {\tt lucaromano2607@gmail.com}}
\footnotetext[4]{Email: {\tt elenapaola.simonf@um.es}}
\renewcommand{\thefootnote}{\arabic{footnote}}

\usepackage{orcidlink}

\begin{document}

{\let\newpage\relax\maketitle}
\maketitle
\def\equationautorefname~#1\null{eq.~(#1)\null}
\def\tableautorefname~#1\null{tab.~(#1)\null}

\vspace{-0.8cm}

\begin{center}

\setcounter{footnote}{0}
\renewcommand{\thefootnote}{\arabic{footnote}}

\vspace{0.5cm}

\vspace{0.5cm}
${}^1${\it Departamento de Electromagnetismo y Electr\'onica, Universidad de Murcia,\\ Campus de Espinardo, 30100 Murcia, Spain }\\
\vspace{0.4cm}
${}^2${\it Departamento de F\'isica, Universidad de Murcia,\\
Campus de Espinardo, 30100 Murcia, Spain}

\vspace{1.cm}


{\bf Abstract}
\end{center}
\begin{quotation}
  {\small 
In this work, we study the dynamics of the bosonic sector of non-relativistic democratic type II supergravity and find some brane solutions. Firstly, upon taking the string limit of the relativistic democratic type II theory, we obtain a finite pseudoaction exhibiting a local dilatation symmetry and the set of equations of motion, including the Poisson equation, that does not follow from the non-relativistic action. Secondly, after finding the non-relativistic Hodge duality relations for the field strengths, we establish the electric formulation of each of these theories. In particular, in type IIB we find two Poisson equations which, in the electric formulation, are SL(2,$\mathbb{R}$) related. Finally, we obtain single non-relativistic brane solutions associated with both the Neveu-Schwarz--Neveu-Schwarz and Ramond-Ramond sectors, as well as non-relativistic F1-D$p$-brane intersections. While some of them can be T-dualized to relativistic configurations, others are genuinely non-relativistic. Interestingly, we obtain a non-relativistic F1-D0-D8 solution in which the Romans mass requires an intrinsic torsion which, in turn, contributes to the electric Neveu-Schwarz--Neveu-Schwarz flux.
}
\end{quotation}


\newpage

\tableofcontents

\section*{Introduction}\addcontentsline{toc}{section}{\protect\numberline{}Introduction}

Relativistic theories admit regimes in which the interplay between space and time is modified, giving rise to new geometric structures that go beyond Lorentzian symmetries. These non-Lorentzian sectors provide alternative perspectives on gravitational phenomena and offer new mechanisms for exploring quantum gravity. For example, non-relativistic (NR) expansions of gravity provide descriptions of Newtonian and post-Newtonian regimes that have been applied to the study of gravitational waves and black hole mergers \cite{VandenBleeken:2017rij, Hansen:2019svu, Hansen:2020wqw, Elbistan:2022plu, Hartong:2023ckn}. On the other hand, ultra-relativistic or Carrollian models are relevant within the context of near-horizon black hole geometry \cite{Donnay:2019jiz, Duval:2014uva} and celestial holography \cite{Bagchi:2022emh, Donnay:2022aba}. 

Non-relativistic limits have also been studied in string theory \cite{Gomis:2000bd, Danielsson:2000gi, Oling:2022fft}. Apart from describing extended objects propagating in non-relativistic backgrounds, NR string theories provide a framework for studying the behaviour of dualities, compactifications and solutions. They also play an important role in the development of non-relativistic holography \cite{Gomis:2005pg, Taylor:2008tg, Christensen:2013lma, Christensen:2013rfa, Harmark:2020vll, Oling:2022fft, Fontanella:2024kyl, Fontanella:2026gaq}.

Furthermore,  non-relativistic supergravity theories have also emerged from critical limits of their relativistic counterparts, including  $\mathcal{N}=1$, 10D supergravity \cite{Bergshoeff:2021bmc, Bergshoeff:2021tfn}, heterotic supergravity \cite{Bergshoeff:2023fcf, Lescano:2025ixp}, 11D supergravity \cite{Blair:2021waq, Bergshoeff:2024nin}, type IIA \cite{Blair:2021waq} and IIB supergravity \cite{Bergshoeff:2023ogz}.

Usually, supergravity theories are written in the so-called \emph{electric formulation}. That is to say, the degrees of freedom (DOFs) of the theory consist of the lower-degree $p$-form potentials which, in turn, naturally couple to the electrically charged objects in the theory \cite{GREEN1984367, GREEN1984285, BERGSHOEFF198775, BERGSHOEFF1988330, Polchinski:1995mt, Cederwall:1996pv}. The electric field strengths admit magnetic duals via Hodge duality, where the latter are locally written in terms of dual $p$-form potentials.

Different from a dual description, the so-called democratic formulation consists of a pseudoaction where both electric and magnetic potentials coexist. Although, a priori, the electric number of DOFs is doubled, it is restored by additionally supplying the Hodge duality relations. The electric formulation is then recovered upon imposing the duality relations on the equations of motion (EOMs) and Bianchi identities arising from the democratic action.

In this work, we are interested in obtaining the NR democratic type II theories (\emph{i.e.}, type IIA, IIB and massive IIA) in a unified framework. With type II gravity, we refer to the theories describing the bosonic sector of type II supergravities. 

The relativistic democratic formulation of type II supergravity \cite{Bergshoeff:2001pv}, where democracy applies to the Ramond-Ramond (RR) $p$-form potentials, has been proven useful for studying many different aspects of the theory. Firstly, it provides the natural DOFs for describing D$p$-branes with $p\ge 4$: these objects naturally couple to magnetic potentials which are not present in the standard formulations \cite{Bergshoeff:2001pv, Kallosh:2001zc, Riccioni:2004nr, deBoer:2012ma}.  Secondly, democratic formulations are also useful within the context of flux compactification: magnetic fluxes wrapping nontrivial internal cycles are easily described using this formulation \cite{Grana:2004bg, Villadoro:2005cu, Balaguer:2024cyb}. Finally, among its \emph{bona fide} properties, let us emphasize that type II democratic supergravity does not contain Chern-Simons terms in the pseudoaction. Interestingly, this is a relevant feature for our purposes, as the critical limit in the presence of Chern-Simons topological terms usually requires a specific treatment \cite{Bergshoeff:2024nin}.

To obtain the NR democratic type II gravity theories, we will perform a critical limit of the relativistic theory, which is based on a generalization of the geometric formulation of Newton-Cartan gravity, the covariant formulation of Newtonian gravity \cite{Cartan1, Cartan2}.

To obtain Newton-Cartan gravity, one can start with the Einstein-Maxwell theory and take the NR limit \cite{Bergshoeff:2015uaa}. The limit can be understood as a four-step procedure. The first step is a decomposition of the flat index, $\hat{A}=\{0, a\}$, into its time and space parts, with $a=1,...,D-1$, where we are considering the theory in $D$ dimensions. This induces the Lorentz symmetry breaking pattern: 
\begin{align*}
\text{SO}(1,D-1)\rightarrow \text{SO}(D-1)\ltimes\mathds{R}^{D-1}\,.
\end{align*}
The second step is an invertible redefinition of fields and symmetry parameters, based on the decomposition above, in terms of would-be NR fields and NR symmetry parameters respectively and a dimensionless parameter that we denote with $\cc{}$. In this step, the vielbein field is redefined as follows:
\begin{align}
E_{\mu}{}^{0}&=\cc{}\tau_{\mu}\,, &E_{\mu}{}^{a}&=e_{\mu}{}^{a}\,.\label{eq:redefNC}
\end{align}
The third step is the substitution of the ansatz in the quantities one wants to study the NR limit of. The final step is sending $\cc{}$ to infinity, avoiding divergent terms. In performing the limit, the Maxwell term is used to cancel the divergent term coming from the Einstein-Hilbert action. The extra U(1) factor coming from the Abelian gauge field provides the central extension that promotes the Galilei algebra to the Bargmann algebra after the limit.

The breaking pattern of Lorentz symmetry induced by the decomposition of the flat space into its time and space parts can be generalized to accommodate extended objects, like $p$-branes. This is realized by decomposing the flat space into a longitudinal and transverse part $\hat{A}=\{A\,, a\}$, with $A=0,...,p$ and $a=p+1,...,D-1$ longitudinal and transverse indices respectively. This decomposition induces the breaking of Lorentz symmetry as
\begin{align*}
\text{SO}(1,D-1)\rightarrow\text{SO}(1,p)\times \text{SO}(D-p-1)\ltimes\mathds{R}^{(p+1)(D-p-1)}\,,
\end{align*}
and it is referred to as the NR $p$-brane limit \cite{Andringa:2010it, Andringa:2012uz}. 
The redefinitions in \autoref{eq:redefNC} are generalized to
\begin{align}
E_{\mu}{}^{A}&=\cc{}\tau_{\mu}{}^{A}\,, &E_{\mu}{}^{a}&=e_{\mu}{}^{a}\,.
\end{align}
In the $p$-brane limit, the cancellation of the divergent contribution arising from the Einstein-Hilbert term in the action is achieved via a $(p+1)$-form gauge field, which plays the role of the vector gauge field in the particle limit, $p=0$ \cite{Bergshoeff:2022fzb, Bergshoeff:2022eog, Hartong:2022lsy}. In this work we focus on the string limit, $p=1$, that results in a particularly natural choice in the context of string theory and supergravity, due to the presence of the Kalb-Ramond 2-form.

In order to obtain a NR theory starting from a relativistic one, it is possible to perform the limit at different levels. Together with the transformation rules, one can perform the limit at the level of the action and/or the EOMs. A characteristic feature of the NR limit is that performing it at the level of the action or the EOMs does not, in general, lead to the same results. It is known that in Neveu-Schwarz-Neveu-Schwarz (NSNS) gravity, the bosonic sector of the minimal supersymmetric supergravity in ten dimensions, the limit of the action leads to a pseudoaction, with one equation missing: the Poisson equation, while the limit of the EOMs includes it \cite{Bergshoeff:2021bmc}. The same holds for similar models where the 2-form is replaced by a $(p+1)$-form potential to support the NR $p$-brane limit \cite{Bergshoeff:2024ipq}. This feature of the limit is related to an emergent local dilatation symmetry. In particular, the presence of this emergent dilatation symmetry is crucial to guarantee that one can obtain the Poisson equation from the NR limit of the EOMs.

In this work, we will show that the NR type IIB theory exhibits two Poisson equations which, in the electric formulation, are related by an SL(2,$\mathbb{R}$) transformation. One is associated with the NSNS 2-form potential and cannot be obtained from the action. The second is associated with the RR 2-form potential and can be obtained from the action; consequently, it does not imply any additional dilatation symmetry. To our knowledge, this is the first theory in which two Poisson equations coexist, each having a different origin from the critical limit viewpoint.

One characteristic feature of the democratic formulation of type II theories is the absence of Chern-Simons terms. This aspect plays a relevant role in taking the NR limit. Indeed, in the electric formulation, the Chern-Simons terms are sources of extra divergences, beyond that coming from the Einstein-Hilbert term, in the action. Those divergent terms are traded for an auxiliary field that enters a $\cc{}$-dependent Hubbard-Stratonovich transformation and makes the action finite\cite{Blair:2021waq, Bergshoeff:2024nin}. In our case, because they are absent in the type II democratic formulation, no auxiliary fields are needed to cancel divergences: the simultaneous presence of electric and magnetic RR potentials leads to a telescopic cancellation among the leading contributions of their kinetic terms. This hierarchy of cancellations automatically truncates at the highest-form field strength of the theory. 

Finally, let us stress that solutions of supergravity theories have fostered the most exciting features of string theory, such as the AdS/CFT conjecture or black hole microscopic descriptions, among others \cite{Strominger:1996sh, Maldacena:1997re}. In the context of this work, we would like to probe the arena of solutions of NR type II democratic supergravity and their most salient features \cite{Mazzucato:2008tr}. While in \cite{Bergshoeff:2021bmc}, NSNS configurations were considered, here we will explore backgrounds involving the RR sector as well. After obtaining the complete set of type II NR EOMs, we consider two types of configurations: (i) backgrounds admitting a longitudinal isometry, which can be obtained via T-duality transformations from a relativistic counterpart \cite{Bergshoeff:2022pzk, Danielsson:2000mu}; and (ii) genuinely non-relativistic solutions that cannot be T-dualized to a configuration that is a solution of the relativistic theory. 
        
The paper is organized as follows.
        
In \autoref{sec:RelTypeII}, we review the relativistic democratic formulation of the bosonic sector of type II supergravity theories as given in \cite{Bergshoeff:2001pv}. We present their bosonic field content, consisting of a common NSNS sector and the specific RR sector for each theory, together with their EOMs and electric-magnetic duality relations. 
        
In \autoref{sec:nonrelativistic}, we show how to take the string NR limit of this theory, cancel the leading-order divergences, and obtain a consistent formulation of the NR action. In \autoref{subsec:Symmetries}, we study the symmetries of the NR action, among which an emergent dilatation symmetry is identified. In \autoref{subsec:EOM} we derive the NR EOMs and give their multiplet structure under Galilean boosts. 
        
In \autoref{subsec:hodge-duality}, we derive the NR Hodge-duality relations and use them to rewrite the democratic EOMs in electric form. Through this rewriting, we compare our NR limit of democratic type II theories with the similar limit starting from a relativistic electric formulation, unveiling the fundamental role played by the democratic field strength hierarchy in canceling the divergences and recovering the Poisson equation. For type IIB, we are also able to identify a second equation that presents the characteristic properties of a Poisson equation for the RR 2-form. The implications of the presence of this equation are discussed in \autoref{sec:sl2}, where we discuss in more detail the SL$(2,\mathbb{R})$ duality for NR type IIB supergravity. 
        
Finally, we dedicate \autoref{sec:solutions} to the study of solutions of the NR theory. 
In \autoref{subsec:NSNSSol}, we study solutions involving only the NSNS sector; in \autoref{subsec:dpbranesSol}, we consider solutions with a non-trivial RR sector and vanishing Romans mass; and in \autoref{subsec:F1-Dp}, we investigate NR intersecting branes.
To conclude, in \autoref{sec:f1d0d8}, we analyze a solution of massive IIA supergravity which consists of a NR F1-D0-D8 configuration that exhibits non-trivial transverse torsion.
        
In \autoref{sec:Notation}, we give a summary of the notation and conventions used in the paper. In \autoref{sec:Buscher}, we report the NR T-duality relations used to map a relativistic solution into a NR one and vice versa. In \autoref{sec:electric displacement}, we derive the Gauss law for the Kalb-Ramond field and show that the transverse torsion contributes to the electric NSNS flux.

We carried out some calculations with Cadabra \cite{Peeters:2007wn, Peeters2018, Peeters:2006kp} and DiffGeo for Mathematica \cite{DiffGeo_2025, Mathematica}.

\section{Relativistic Democratic Type II Theories}
\label{sec:RelTypeII}

In this section, we present the democratic formulation of the bosonic sector of type IIA (massless and massive) and type IIB supergravity, whose NR limit we consider in \autoref{sec:nonrelativistic}. We will use the term ``type II'' when referring to all of them simultaneously.

The bosonic part of type IIA and IIB supergravity contains a common, NSNS, sector consisting of a metric tensor $g_{\mu\nu}$, a Kalb-Ramond 2-form $B_{\mu\nu}$ and a dilaton $\Phi$. The difference in the spectra of the two theories resides in the RR fields. Type IIA contains odd-rank potentials, while type IIB contains even-rank differential-form potentials. In the standard formulation of type IIA and type IIB supergravities, the former contains a 1-form and a 3-form, while the latter contains a 0-form, a 2-form and a 4-form potential. A massive version of type IIA,  also referred to as Romans’ massive type IIA theory \cite{Romans:1985tz} contains an additional massive parameter. 

However, there exists an alternative formulation of type II theories, the so-called democratic formulation, where the Ramond-Ramond sector is extended to include all the potentials appearing in the string theory spectrum \cite{Bergshoeff:2001pv}.\footnote{See also \cite{Fernandez-Melgarejo:2023kwk} for a manifestly SL$(2,\mathbb{R})$ democratic formulation of type IIB supergravity where the NSNS 0-form and the 2-form potentials have also been dualized.} This implies that the RR sector of type IIA is extended by 5- and 7-forms, massive type IIA by an additional 9-form potential whose 10-form field strength is dual to the massive parameter, while that of type IIB is extended by 6- and 8-form potentials.

The democratic type II supergravity formulation consists of a pseudoaction that yields a set of EOMs which, upon the Hodge duality relations among the electric and magnetic field strengths, result in the set of Bianchi identities (BIs) and EOMs of the standard type II supergravity formulation. Interestingly, while the relation with the standard formulation can only be made at the level of the EOMs/BIs, this pseudoaction does not contain any Chern-Simons term. In this work, we show that the democratic formulation provides a particularly natural framework for studying the non-relativistic limit.

We call type IIA the theory that includes the massive parameter, without distinguishing between the massive and massless cases; the latter is recovered by setting the parameter consistently to zero.

The pseudoaction is given by 
 \begin{align}
\mathcal{S}=\int d^{10}x \sqrt{-g}  \Big[{\rm e}^{-2\Phi}\Big(\R + 4\partial_{\mu}\Phi\partial^{\mu}\Phi - \frac{1}{2}H\cdot H \Big) - \frac{1}{4}\sum\limits_{n=N_{0}}^{N_{1}}G_{(2n)} \cdot G_{(2n)}\Big]\label{eq:typeIIaction} \,,
\end{align}
where $H$ is a 3-form field strength and $G_{(2n)}$ is a $2n$-form field strength satisfying, respectively, the Bianchi identities
\begin{align}
d H =&\ 0 \ ,
&
dG_{(2n)} - H \wedge G_{(2n-2)}
=&\ 0
\ .
\end{align}
These identities are locally solved for the following field strengths $H$ and $G_{(2n)}$:
\begin{subequations}
\begin{align}
H_{\mu\nu\rho}&=3\partial_{[\mu}B_{\nu\rho]}\,,\\
G_{\mu_{1}...\mu_{2n}}&=2n\partial_{[\mu_{1}}C_{\mu_{2}...\mu_{2n}]}-{2n\choose 3} H_{[\mu_{1}\mu_{2}\mu_{3}}C_{\mu_{4}...\mu_{2n}]}+G_{(0)} \frac{(2n)!}{n!2^{n}}B_{[\mu_{1}\mu_{2}}B_{\mu_{3}\mu_{4}}...B_{\mu_{2n-1}\mu_{2n}]}\,,
\end{align}
\end{subequations}
or, in differential form notation,
\begin{subequations}
\begin{align}
H&=dB\,,\\
G_{(2n)}&=dC_{(2n-1)}-H\wedge C_{(2n-3)}+G_{(0)} {\rm e}^{B}
\,,
\end{align}
\end{subequations}
and 
\begin{align}
G_{(2n)}\cdot G_{(2n)}=\frac{1}{(2n)!}G_{\mu_{1}...\mu_{2n}}G^{\mu_{1}...\mu_{2n}}\,.
\end{align}
Note that we identify the Romans mass as $G_{(0)}$, which, according to its Bianchi identity, is constant. We have denoted with $N_{0}$ and $N_{1}$ the minimum and maximum in the sum over the RR field strength. They depend on the theory considered. For the type IIA and type IIB theories $n$ takes values over the integers and half-integers, respectively,
\begin{align}
n=\left\{
\begin{array}{lcc}
0,\,1,\, 2,\, ...,\, 5&&\text{for type IIA}\\
\frac{1}{2},\, \frac{3}{2},\, ...,\, \frac{9}{2}&&\text{for type IIB}.\\
\end{array}\right.\label{eq:nvalues}
\end{align}
We define the equations of motion corresponding to  the pseudoaction \autoref{eq:typeIIaction} by:
\begin{align}
\delta \mathcal{S}=& \int\,d^{10}x\, \sqrt{-g}\,\bigg\{ {\rm e}^{-2\Phi}\bigg[-4[\Phi]\delta\Phi + \bigg(-[G]^{\mu\nu}+g^{\mu\nu}[\Phi]\bigg)\delta g_{\mu\nu}+\nonumber\\
&+\frac{1}{2}\bigg([B]^{\mu\nu}-\frac{1}{2}{\rm e}^{2\Phi}\sum\limits_{n=N_{0}}^{N_{1}}\frac{1}{(2n-3)!}C_{\rho_{1}...\rho_{2n-3}}[C_{(2n-1)}]^{\mu\nu\rho_{1}...\rho_{2n-3}}\bigg)\delta B_{\mu\nu}\bigg]+\nonumber\\
&+\sum\limits_{n=N_{0}}^{N_{1}}\frac{1}{2(2n-1)!}[C_{(2n-1)}]^{\mu_{1}...\mu_{2n-1}}\delta C_{\mu_{1}...\mu_{2n-1}}\bigg\}\,.
\end{align}
Consequently, we find the following expressions:
\begin{subequations}
\begin{align}
[G]^{\mu\nu}&=R^{\mu\nu}-\frac{1}{4}H^{\mu}{}_{\rho_{1}\rho_{2}}H^{\nu\rho_{1}\rho_{2}}+2 \nabla^{\mu}\partial^{\nu}\Phi+\nonumber\\
&+\frac{1}{8}{\rm e}^{2\Phi}g^{\mu\nu} \sum\limits_{n=N_{0}}^{N_{1}} G_{(2n)} \cdot G_{(2n)}+\nonumber\\
&-\frac{1}{4}{\rm e}^{2\Phi} \sum\limits_{n=N_{0}}^{N_{1}} \frac{1}{(2n-1)!} G^{\mu}{}_{\rho_{1}...\rho_{2n-1}} G^{\nu \rho_{1}...\rho_{2n-1}}\,,\\
\nonumber\\
[\Phi]&=\frac{1}{2}{\rm R}-\frac{1}{4\cdot 3!}H_{\mu\nu\rho}H^{\mu\nu\rho}+2\nabla_{\mu}\partial^{\mu}\Phi-2 \partial_{\mu}\Phi\partial^{\mu}\Phi\,,\\
\nonumber\\
[B]^{\mu\nu}&=\nabla_{\rho}H^{\rho\mu\nu}-2\partial_{\rho}\Phi\, H^{\rho\mu\nu}+\nonumber\\
&-\frac{1}{2}{\rm e}^{2\Phi}\sum\limits_{n=N_{0}}^{N_{1}}\frac{1}{(2n-2)!}G^{\mu\nu\rho_{1}...\rho_{2n-2}}G_{\rho_{1}...\rho_{2n-2}}\,,\\
\nonumber\\
[C_{(2n-1)}]^{\mu_{1}...\mu_{2n-1}}&=\nabla_{\nu}G^{\nu\mu_{1}...\mu_{2n-1}}+\frac{1}{3!}H_{\nu_{1}\nu_{2}\nu_{3}}G^{\nu_{1}\nu_{2}\nu_{3}\mu_{1}...\mu_{2n-1}}\,,
\end{align}\label{eq:RelEOM}
\end{subequations}
with $\nabla_{\mu}$ denoting the Levi-Civita covariant derivative. We assume that the fields independent of the metric are those with lower indices. The action is invariant under diffeomorphisms, local Lorentz, and gauge transformations. We report here the Lorentz and gauge transformations, since the diffeomorphism will be unaffected by the non-relativistic limit:
\begin{subequations}
\begin{align}
\delta E_{\mu}{}^{\hat{A}}&=\Lambda^{\hat{A}}{}_{\hat{B}}E_{\mu}{}^{\hat{B}}\,,\\
\delta \Phi&=0\,,\\
\delta B&=d\Theta\,,\\
\delta  C_{(2n-1)}&=(d\Sigma-G_{(0)}\Theta)\wedge {\rm e}^{B}\,,
\end{align}\label{eq:reltransformations}
\end{subequations}
where $E_{\mu}{}^{\hat{A}}$ is the ten-dimensional vielbein, related to the metric by $g_{\mu\nu}=E_{\mu}{}^{\hat{A}}E_{\nu}{}^{\hat{B}}\eta_{\hat{A}\hat{B}}$, the parameter of the gauge transformations is:
\begin{align}
\Sigma&=\sum\limits_{n}\Sigma_{(n)}\,,
\end{align}
with the subscript $(n)$ denoting the rank of the form and $\Theta$ is a 1-form. We have introduced the flat ten-dimensional index $\hat{A}$, and we have adopted differential form notation. For details about our notation and conventions, we refer the reader to \autoref{sec:Notation}. It is useful to report here the explicit form of the gauge transformation of the Kalb-Ramond 2-form and the RR fields: 
\begin{subequations}
\begin{align}
\delta B_{\mu\nu}&=2\partial_{[\mu}\Theta_{\nu]}\,,\\
\delta C_{\mu_{1}...\mu_{2n-1}}&=\sum\limits_{k}\frac{(2n-1)!}{(2n-2k-2)!k!2^{k}}\partial_{[\mu_{1}}\Sigma_{\mu_{2}...\mu_{2n-1-2k}}B_{\mu_{2n-2k}\mu_{2n-2k+1}}...B_{\mu_{2n-2}\mu_{2n-1}]}+\nonumber\\
&-G_{(0)}\frac{(2n-1)!}{(n-1)!2^{n-1}}\Theta_{[\mu_{1}}B_{\mu_{2}\mu_{3}}...B_{\mu_{2n-2}\mu_{2n-1}]}\,.
\end{align}
\end{subequations}

\section{Non-Relativistic Democratic Type II Theories}
\label{sec:nonrelativistic}
In this section, we study the NR limit of the type II theories in the democratic formulation. As a first step, we define an ansatz for the limit: we expand our relativistic fields in terms of would-be NR fields, introducing a dimensionless parameter that we denote by $\cc{}$. The ansatz that we consider is that defined in \cite{Bergshoeff:2023ogz, Bergshoeff:2022iss}, extended to the higher rank form potentials:
\begin{subequations}
\label{eq:ansatze}
\begin{align}
E_{\mu}{}^{A}&=\cc{}\tau_{\mu}{}^{A}\,,\\
E_{\mu}{}^{a}&=e_{\mu}{}^{a}\,,\\
E^{\mu}{}_{A}&=\frac{1}{\cc{}}\tau^{\mu}{}_{A}\,,\\
E^{\mu}{}_{a}&=e^{\mu}{}_{a}\,,\\
\Phi &=\phi +\ln \cc{}\,,\\
B_{\mu\nu}&=\cc{2}\tau_{\mu}{}^{A}\tau_{\nu}{}^{B}\epsilon_{AB}+b_{\mu\nu}\,,\\
C_{\mu_{1}...\mu_{2n-1}}&=(2n-1)(n-1)\cc{2}\epsilon_{AB} \tau_{[\mu_{1}}{}^{A}\tau_{\mu_{2}}{}^{B}k_{\mu_{3}...\mu_{2n-1}]}+k_{\mu_{1}...\mu_{2n-1}}\,,
\end{align}
\end{subequations}
where, for each type II theory, $n$ runs over the values given in \autoref{eq:nvalues}, except for $n=0$. The last two of \autoref{eq:ansatze} can be rewritten in the language of differential forms as
\begin{subequations}
\begin{align}
B&= L+b=\cc{2}l+b\,,\\
C_{(2n-1)}&= L\wedge k_{(2n-3)}+k_{(2n-1)}=\cc{2}l\wedge k_{(2n-3)}+k_{(2n-1)}\,,
\end{align}
\end{subequations}
where
\begin{align}
L=\cc{2}l=\frac{1}{2}\cc{2}\tau_{\mu}{}^{A}\tau_{\nu}{}^{B}\epsilon_{AB}dx^{\mu}\wedge dx^{\nu}\,.
\end{align}
This implies 
\begin{align}
dL&=\frac{1}{3!}(dL)_{\mu\nu\rho}dx^{\mu}\wedge dx^{\nu}\wedge dx^{\rho}=\frac{1}{2}\cc{2} t_{[\mu\nu}{}^{A}\tau_{\rho]}{}^{B}\epsilon_{AB}dx^{\mu}\wedge dx^{\nu}\wedge dx^{\rho}\,.
\end{align}
Then we have
\begin{subequations}
\label{eq:BCAnsatz}
\begin{align}
H&=dB=\cc{2}dl+h\,,\\
h&=db\,,\\
G_{(2n)}&= L \wedge r_{(2n-2)}+r_{(2n)},
\end{align}
\end{subequations}
that is  explicitly 
\begin{subequations}
\begin{align}
H_{\mu\nu\rho}=&3\cc{2} t_{[\mu\nu}{}^{A}\tau_{\rho]}{}^{B}\epsilon_{AB}+h_{\mu\nu\rho}\,,\\
G_{\mu_{1}...\mu_{2n}}=& \cc{2} n (2n-1) \epsilon_{AB}\tau_{[\mu_{1}}{}^{A}\tau_{\mu_{2}}{}^{B}r_{\mu_{3}...\mu_{2n}]}+r_{\mu_{1}...\mu_{2n}}\,,
\end{align}
\end{subequations}
where
\begin{subequations}
\begin{align}
r_{(2n)}&=dk_{(2n-1)}-h\wedge k_{(2n-3)}+r_{(0)} {e}^{b}\,,\\
r_{\mu_{1}...\mu_{2n}}&=2n\partial_{[\mu_{1}}k_{\mu_{2}...\mu_{2n}]}-{2n\choose 3} h_{[\mu_{1}\mu_{2}\mu_{3}}k_{\mu_{4}...\mu_{2n}]}+r_{(0)} \frac{(2n)!}{n!2^{n}}b_{[\mu_{1}\mu_{2}}b_{\mu_{3}\mu_{4}}...b_{\mu_{2n-1}\mu_{2n}]}\,.
\end{align}
\end{subequations}
Note that the massive parameter, $G_{(0)}$, is just renamed to  $r_{(0)}$ in the redefinition ansatz. 

In view of the non-relativistic limit, it is useful to report here the expression for the flat components of the field strengths
\begin{subequations}
\begin{align}
H_{abc}&=h_{abc}\,,\\
H_{Aab}&=-\cc{}\epsilon_{AB}t_{ab}{}^{B}+\frac{1}{\cc{}}h_{Aab}\,,\\
H_{ABa}&=2 \epsilon_{C[A}t_{B]a}{}^{C}+\frac{1}{\cc{2}}h_{ABa}\,,\\
G_{a_{1}...a_{2n}}&=r_{a_{1}...a_{2n}}\,,\\
G_{Aa_{1}...a_{2n-1}}&=\frac{1}{\cc{}}r_{Aa_{1}...a_{2n-1}}\,,\\
G_{ABa_{1}...a_{2n-2}}&= \epsilon_{AB}r_{a_{1}...a_{2n-2}}+\frac{1}{\cc{2}}r_{ABa_{1}...a_{2n-2}}\,.
\end{align}\label{eq:expansionG}
\end{subequations}
We recall that curved indices are converted into flat indices with the relativistic or non-relativistic vielbein for relativistic and non-relativistic quantities, respectively; see \autoref{sec:Notation}. We also introduce the following notation for an $n$-form carrying $k$ longitudinal indices and $n-k$ transverse indices, $f_{(k|n-k)}$. Using the ansatze defined above, we perform the non-relativistic limit of the pseudoaction, the equations of motion, symmetries and duality relations.

\subsection{Action}\label{subsec:Action}
We study the limit at the level of the pseudoaction. Considering \autoref{eq:typeIIaction} and the ansatze \autoref{eq:ansatze}, it is clear that a cancellation of divergences is possible only separately in the NSNS and RR sectors, due to the different dilaton factor. In the NSNS sector, there is a cancellation between the power $\cc{2}$ coming from the Ricci scalar and the Kalb-Ramond form kinetic term \cite{Gomis:2000bd, Bergshoeff:2021bmc}: 
\begin{subequations}
\begin{align}
\R&=-\frac{1}{4}\cc{2}t_{abA}t^{abA}+\mathcal{O}(\cc{0})\,,\\
H_{\mu\nu\rho}H^{\mu\nu\rho}&=-3 \cc{2}t_{abA}t^{abA}+\mathcal{O}(\cc{0})\,. 
\end{align}
\end{subequations}
The sub-leading order of the NSNS sector then occurs at $\cc{0}$ power, considering also the $\cc{}$ power coming from the determinant and the dilaton factor. This should be compared with that of the RR sector. Now we examine the RR part of the action. From \autoref{eq:expansionG} we realize that the leading power of the term  $G_{(2n)}\cdot G_{(2n)}$ could be $\cc{0}$. This, combined with the $\cc{2}$ power of the determinant, would give a diverging contribution with respect to that coming from the NSNS sector. Studying in detail the expansion we see that 
\begin{align}
&\sum\limits_{n=N_{0}}^{N_{1}}G_{(2n)} \cdot G_{(2n)}=\nonumber\\
&=\sum\limits_{n=N_{0}}^{N_{1}}\frac{1}{(2n)!}\Big(r_{a_{1}...a_{2n}}r^{a_{1}...a_{2n}}+n(2n-1)\epsilon_{AB}r_{a_{1}...a_{2n-2}}\epsilon^{AB}r^{a_{1}...a_{2n-2}}\Big)+\mathcal{O}(\cc{-2})\,.
\end{align}
Thus, the diverging term in the RR sector is 
\begin{align}
\sum\limits_{n=N_{0}}^{N_{1}}\frac{1}{(2n)!}\Big(r_{a_{1}...a_{2n}}r^{a_{1}...a_{2n}}-2n(2n-1)r_{a_{1}...a_{2n-2}}r^{a_{1}...a_{2n-2}}\Big) \,.
\end{align}
In type IIA, this term is explicitly
\begin{align}
\sum\limits_{n=0,\, n\in \mathbf{N}}^{5}\frac{1}{(2n)!}\Big(r_{a_{1}...a_{2n}}r^{a_{1}...a_{2n}}-2n(2n-1)r_{a_{1}...a_{2n-2}}r^{a_{1}...a_{2n-2}}\Big)=\frac{1}{10!}r_{a_{1}...a_{10}}r^{a_{1}...a_{10}}=0
\end{align}
since the transverse index can take at most eight values. An analogous argument applies to type IIB. The cancellation of the $\cc{2}$ term in the RR sector of the (massive) type IIA theory relies on the presence of the 9-form potential and consequently on its 10-form field strength. The 9-form potential is not present in the massless type IIA theory, implying that the cancellation mechanism described above is spoiled. The resulting divergent part is of the form $r_{(0|8)}^{2}$. This issue can eventually be solved by using the Hubbard-Stratonovich method or, at the level of the equations of motion, by adding a 9-form potential and supplementing them with a constraint \cite{Bergshoeff:2024ipq}. The path we follow is to take the limit of the massive theory and then obtain the NR massless theory by performing an appropriate truncation.\\

Thus, we have shown that the diverging part of the RR sector vanishes, leaving us with a finite term, at the same order as the NSNS sector. Remarkably, this cancellation is strongly related to the democratic nature of our model. In particular, democratization allowed us to avoid the Chern-Simons term and did not require the introduction of Lagrange multipliers to tame the divergences. This procedure can be compared with that carried out in \cite{Blair:2021waq, Bergshoeff:2025grj} for the eleven-dimensional case. Computing the sub-leading contribution of the action term, we find that the NR limit of the pseudoaction gives
\begin{align}
\mathcal{S}_{NR}&=\int d^{10}x\,\, \detE\,  \Big[{\rm e}^{-2\phi}\Big(\, h^{\mu\nu}\RicNR_{\mu\nu}-2\Ct^{a}{}_{aA}{}^{A}+4\partial_{a}\phi\partial^{a}\phi-\frac{1}{12}h^{abc}h_{abc}+\nonumber\\
&-\frac{1}{2}\epsilon^{AB}t^{ab}{}_{A}h_{Bab}-t^{aAB}t_{a(AB)}-\frac{1}{2}t^{aA}{}_{A}t_{aB}{}^{B}\Big)+\nonumber\\
&-\frac{1}{4}\sum\limits_{n=1/2}^{5}\frac{1}{(2n-1)!}r_{Aa_{1}...a_{2n-1}}r^{Aa_{1}...a_{2n-1}}
-\frac{1}{4}\sum\limits_{n=0}^{4}\frac{1}{(2n)!}\epsilon_{AB}\, r_{a_{1}...a_{2n}}r^{ABa_{1}...a_{2n}}\Big]\,, \label{eq:NRaction}
\end{align}
where the sum over the non-relativistic RR fields should be understood as running over integer or half-integer values depending on the theory, and $\nablaNR_{\mu}$ and $\RicNR_{\mu\nu}$ denote respectively the NR covariant derivative and ``non-relativistic Ricci tensor'' defined with respect to the connection $\GammaNR_{\mu\nu}^{\rho}$ introduced in \autoref{sec:Geometry}. We have also used the notation 
\begin{align}
\Ct_{\mu\nu\rho}{}^{A}=\nablaNR_{\mu} t_{\nu\rho}{}^{A}\,.
\end{align}
We remark that $\RicNR_{\mu\nu}$ is formally defined as a NR Ricci tensor just by analogy with the relativistic case, but it does not share important properties of its relativistic analog; for example, it is not boost invariant. It should be thought of as an efficient way to organise the results of calculation rather than a truly geometric quantity. We discuss the symmetries of the action in the next subsection. 

\subsection{Symmetries}
\label{subsec:Symmetries}
In this subsection, we focus on the NR limit of the transformation rules 
\autoref{eq:reltransformations}. To take the NR limit of the transformation rules, we need to supplement the ansatz \autoref{eq:ansatze} with an ansatz for the symmetry parameters. We consider the following:
\begin{align}
\Lambda_{AB}&=\lambda_{AB}\,,&\Lambda_{ab}&=\lambda_{ab}\,,&\Lambda_{Aa}&=\frac{1}{\cc{}}\lambda_{Aa}\,,&\Sigma&=\sigma\,,&\Theta&=\theta\,,
\end{align}
where, for the gauge transformation parameters, we have used differential form notation.  It is straightforward to check that the transformation rules do not develop divergences in the limit $\cc{}\rightarrow \infty$. We obtain the NR gauge transformations
\begin{subequations}
\begin{align}
\delta b&=d\theta\,,\\
\delta k_{(2n-1)}&=(d\sigma-r_{(0)}\theta)\wedge  {\rm e}^{b}\,.
\end{align}
\end{subequations}
Under longitudinal Lorentz, transverse rotation and boost, we get the following NR transformations:
\begin{subequations}
\begin{align}
\delta \tau_{\mu}{}^{A}&=\lambda^{A}{}_{B}\tau_{\mu}{}^{B}\,,\\
\delta e_{\mu}{}^{a}&=\lambda^{a}{}_{b}e_{\mu}{}^{b}+\lambda^{a}{}_{A}\tau_{\mu}{}^{A}\,,\\
\delta \tau^{\mu}{}_{A}&=\lambda_{A}{}^{B}\tau^{\mu}{}_{B}+\lambda_{A}{}^{a}e^{\mu}{}_{a}\,,\\
\delta e^{\mu}{}_{a}&=\lambda_{a}{}^{b}e^{\mu}{}_{b}\,,\\
\delta \phi&=0\,,\\
\delta b_{\mu\nu}&=2 \lambda^{A}{}_{a}\tau_{[\mu}{}^{B}e_{\nu]}{}^{a}\epsilon_{AB}\,,\\
\delta k_{\mu_{1}...\mu_{2n-1}}&= (2n-1)(2n-2)\epsilon_{AB}\lambda^{A}{}_{a}\tau_{[\mu_{1}}{}^{B}e_{\mu_{2}}{}^{a}k_{\mu_{3}...\mu_{2n-1}]}\,.
\end{align}
\label{eq: Lorentz transformations}
\end{subequations}
The NR NSNS fields together with their transformations define string Newton-Cartan geometry. Furthermore, we also have
\begin{subequations}
\begin{align}
\delta h_{\mu\nu\rho}&=3\epsilon_{AB}\Big(2\partial_{[\mu}\lambda^{A}{}_{a}\tau_{\nu}{}^{B}e_{\rho]}{}^{a}+\lambda^{A}{}_{a}t_{[\mu\nu}{}^{B}e_{\rho]}{}^{a}-\lambda^{A}{}_{a}\tau_{[\mu}{}^{B}z_{\nu\rho]}{}^{a}\Big)\,,\\
\delta r_{\mu_{1}...\mu_{2n}}&=2n(2n-1)\epsilon_{AB}\lambda^{A}{}_{a}\tau_{[\mu_{1}}{}^{B}e_{\mu_{2}}{}^{a}r_{\mu_{3}...\mu_{2n}]}\,,
\end{align}
\label{eq: field strengths boosts}
\end{subequations}
that imply
\begin{subequations}
\begin{align}
\delta r_{a_{1}...a_{2n}}&=0\,,\\
\delta r_{Aa_{1}...a_{2n-1}}&=\lambda_{A}{}^{b}r_{ba_{1}...a_{2n-1}}+(2n-1)\epsilon_{BA}\lambda^{B}{}_{[a_{1}}r_{a_{2}...a_{2n-1}]}\,,\\
\delta r_{ABa_{1}...a_{2n-2}}&=-2\lambda_{[A}{}^{b}r_{B]ba_{1}...a_{2n-2}}-(-)^{2n}2(2n-2)\lambda^{C}{}_{[a_{1}}r_{a_{2}...a_{2n-2}][B}\epsilon_{A]C}\,.
\end{align}
\end{subequations}
The NR action, \autoref{eq:NRaction}, is invariant under all the transformations derived here.
\subsubsection{Dilatation Symmetry}
On top of the symmetries discussed in the previous subsection, the action that we have derived is also invariant under an emergent local dilatation symmetry \cite{Bergshoeff:2021bmc, Bergshoeff:2021tfn} 
\begin{subequations}
\begin{align}
\delta_{D} \tau_{\mu}{}^{A}&=\lambda_{D}\tau_{\mu}{}^{A}\,,\\
\delta_{D} e_{\mu}{}^{a}&=0\,,\\
\delta_{D} \phi &=\lambda_{D}\,,\\
\delta_{D} b_{\mu\nu}&=0\,,\\
\delta_{D} k_{\mu_{1}...\mu_{2n-1}}&=0\,.
\end{align}
\end{subequations}
This is a trivial extension of the symmetry found in the NSNS sector \cite{Bergshoeff:2021bmc}.

\subsection{Equations of Motion}
\label{subsec:EOM}
We have shown how the NR limit works at the level of the action; now, we study the EOMs. Performing the limit at the level of the EOMs amounts to plugging the ansatze \autoref{eq:ansatze} into the relativistic field equations and taking the limit $\cc{}$ going to infinity. This procedure always selects the leading order in the expansion in $\cc{}$ of each equation. However, in doing this, if two or more equations have linearly dependent leading orders in their expansion, the resulting limit will not preserve the number of equations, resulting in some loss of information. The way to avoid this is to properly combine the EOMs, before taking the limit, in such a way as to minimize the number of $\cc{}$ powers appearing in their expansion \cite{Bergshoeff:2021bmc}.  In the present case we consider the combinations:
\begin{subequations}
\begin{align}
[P_{\pm}]&=[G]_{A}{}^{A}\mp \frac{1}{2}[B]^{AB}\epsilon_{AB}\,,\label{eq:PoissonCombinationNS}\\
[V_{\pm}]_{Aa}&=[G]_{Aa}\mp \frac{1}{2}[B]_{a}{}^{B}\epsilon_{AB}\,,\\
[R_{(2n-1)\pm}]_{a_{1}...a_{2n-1}}&=2 [C_{(2n-1)}]_{a_{1}...a_{2n-1}}\pm  [C_{(2n+1)}]_{a_{1}...a_{2n-1}AB}\epsilon^{AB}\,.
\end{align}
\end{subequations}
These combinations ensure that the limit preserves the number of equations and will allow us to obtain the Poisson equation(s).
Performing the NR limit, we get the following set of equations:
\begin{subequations}
\begin{align}
\accentset{(+2)}{[P_{-}]}&=t_{abA}t^{abA}+{\rm e}^{2\phi}\sum\limits_{n=0}^{4}\frac{1}{(2n)!}\, r_{a_{1}...a_{2n}} r^{a_{1}...a_{2n}}\,,\\
\nonumber\\
\accentset{(-2)}{[P_{+}]}&=\tau^{\mu\nu}\RicNR_{\mu\nu}-2\Ct^{A}{}_{AB}{}^{B}
-\frac{1}{2}\epsilon^{AB}\Ch^{a}{}_{aAB}+2\tau^{\mu\nu}\accentset{(nr)}{\nabla}_{\mu}\partial_{\nu}\phi+\nonumber\\
&+\partial_{\mu}\phi\,(2\tau^{\mu A}t_{AB}{}^{B}+\epsilon^{AB}e^{\mu a}h_{ABa})-\frac{1}{4}h^{Aab}h_{Aab}-\epsilon^{AB}t^{Ca}{}_{A}h_{BCa}+\nonumber\\
&+\frac{1}{2}\epsilon^{AB}t^{Ca}{}_{C}h_{ABa}-2t^{AB}{}_{B}t_{AC}{}^{C}+t^{AB}{}_{A}z_{Ba}{}^{a}+\frac{1}{2}t^{AaB}z_{ABa}+\nonumber\\
&-\frac{1}{8}{\rm e}^{2\phi}\sum\limits_{n=1}^{5}\frac{1}{(2n-2)!}r_{ABa_{1}...a_{2n-2}}r^{ABa_{1}...a_{2n-2}}\,,\label{eq:Poissoneq}\\
\nonumber\\
\accentset{(-1)}{[V_{+}]}_{Aa}&=\RicNR_{Aa}-\Ct_{aAB}{}^{B}+\Ct_{(AB)a}{}^{B}+\frac{1}{2}\Ct^{B}{}_{aBA}+\frac{1}{2}\epsilon_{AB}\Ch_{ba}{}^{bB}+\nonumber\\
&-2\partial^{B}\phi\, t_{a\{AB\}}+2e^{\nu}{}_{a}\tau^{\mu}{}_{A}\accentset{(nr)}{\nabla}_{\mu}\partial_{\nu}\phi+\epsilon_{A}{}^{B}\partial^{b}\phi\, h_{aBb}-t_{a[AB]}(t^{BC}{}_{C}+z^{Bb}{}_{b})+\nonumber\\
&-t_{a}{}^{BC}t_{A(BC)}+t^{b}{}_{[AB]}z^{B}{}_{(ab)}-\frac{1}{2}t_{B}{}^{bB}z_{A(ab)}-\frac{1}{2}t_{aB}{}^{B}z_{Ab}{}^{b}-\frac{1}{4}h_{a}{}^{bc}h_{Abc}+\nonumber\\
&+\frac{1}{2}\epsilon_{A}{}^{B}t^{Cb}{}_{C}h_{aBb}+\frac{1}{2}\epsilon^{BC}t_{AbB}h_{aC}{}^{b}+\frac{1}{2}\epsilon^{BC}t_{abB}h_{AC}{}^{b}+\nonumber\\
&-\frac{1}{4}{\rm e}^{2\phi}\sum\limits_{n=0}^{7/2}\frac{1}{(2n)!}r_{a}{}^{Bb_{1}...b_{2n}}r_{ABb_{1}...b_{2n}}+\nonumber\\
&+\frac{1}{4}{\rm e}^{2\phi}\epsilon_{A}{}^{B}\sum\limits_{n=1/2}^{4}\frac{1}{(2n-1)!}r^{Cb_{1}...b_{2n-1}}r_{aBCb_{1}...b_{2n-1}}\,,\\
\nonumber\\
\accentset{(+1)}{[V_{-}]}_{Aa}&=e^{\mu}{}_{a}h^{\nu\rho}\Ct_{\nu\mu\rho A}-2e^{\mu b}\partial_{\mu}\phi\, t_{abA}+\frac{1}{2}\epsilon_{AB}t^{bcB}h_{abc}-t_{a}{}^{bB}t_{AbB}+\nonumber\\
&-\frac{1}{2}{\rm e}^{2\phi}\sum\limits_{n=1/2}^{4}\frac{1}{(2n-1)!}r_{a}{}^{b_{1}...b_{2n-1}}r_{Ab_{1}...b_{2n-1}}+\nonumber\\
&-\frac{1}{2}{\rm e}^{2\phi}\sum\limits_{n=0}^{7/2}\frac{1}{(2n)!}\epsilon_{A}{}^{B}r^{b_{1}...b_{2n}}r_{aBb_{1}...b_{2n}}\,,\\
\nonumber\\
\accentset{(0)}{[\Phi]}&=\frac{1}{2}h^{\mu\nu}\RicNR_{\mu\nu}-h^{\mu\nu}\tau^{\rho A}\Ct_{\mu\nu\rho A}+2h^{\mu\nu}\accentset{(nr)}{\nabla}_{\mu}\partial_{\nu}\phi-2 h^{\mu\nu}\partial_{\mu}\phi\partial_{\nu}\phi-2e^{\mu a}t^{A}{}_{aA}\partial_{\mu}\phi+\nonumber\\
&-\frac{1}{24}h^{abc}h_{abc}-\frac{1}{4}\epsilon^{AB}t^{ab}{}_{A}h_{Bab}-\frac{1}{2}t^{aAB}t_{a(AB)}-\frac{1}{4}t^{aA}{}_{A}t_{aB}{}^{B}\,,\\
\nonumber\\
\accentset{(0)}{[G]}_{ab}&=\RicNR_{(ab)}+2e^{\mu}{}_{(a}e^{\nu}{}_{b)}\accentset{(nr)}{\nabla}_{\mu}\partial_{\nu}\phi-\Ct_{(ab)A}{}^{A}+\frac{1}{2}t_{aA}{}^{A}t_{bB}{}^{B}-t_{a}{}^{AB}t_{b(AB)}+\nonumber\\
&-\frac{1}{4}h_{a}{}^{cd}h_{bcd}+\epsilon_{AB}t_{(a}{}^{dA}h_{b)}{}^{B}{}_{d}+\nonumber\\
&-\frac{1}{4}{\rm e}^{2\phi}\sum\limits_{n=0}^{7/2}\frac{1}{(2n)!}r_{a}{}^{Ac_{1}...c_{2n}}r_{bAc_{1}...c_{2n}}+\nonumber\\
&-\frac{1}{4}\epsilon^{AB}{\rm e}^{2\phi}\sum\limits_{n=1/2}^{4}\frac{1}{(2n-1)!}r_{(a}{}^{c_{1}...c_{2n-1}}r_{b)ABc_{1}...c_{2n-1}}+\nonumber\\
&+\frac{1}{8}\delta_{ab}{\rm e}^{2\phi}\sum\limits_{n=1/2}^{9/2}\frac{1}{(2n-1)!}r^{Aa_{1}...a_{2n-1}}r_{Aa_{1}...a_{2n-1}}+\nonumber\\
&+\frac{1}{8}\delta_{ab}\epsilon^{AB}{\rm e}^{2\phi}\sum\limits_{n=0}^{4}\frac{1}{(2n)!}r^{a_{1}...a_{2n}}r_{ABa_{1}...a_{2n}}\,,\\
\nonumber\\
\accentset{(0)}{[G]}_{\{AB\}}&=2\partial^{a}\phi\, t_{a\{AB\}}-\Ct^{a}{}_{a\{AB\}}-t_{\{A}{}^{aD}t_{B\}aD}+\frac{1}{2}\epsilon_{\{A}{}^{D}h_{B\}ab}t^{ab}{}_{D}+\nonumber\\
&-\frac{1}{4}{\rm e}^{2\phi}\sum\limits_{n=1/2}^{9/2}\frac{1}{(2n-1)!}r_{\{A}{}^{b_{1}...b_{2n-1}}r_{B\}b_{1}...b_{2n-1}}\,,\\
\nonumber\\
\accentset{(0)}{[B]}_{ab}&=2\epsilon^{AB}\partial_{A}\phi\,t_{abB}-\epsilon^{AB}\Ct_{AabB}+\Ch_{dab}{}^{d}-t^{Ad}{}_{A}h_{abd}-2\partial^{c}\phi\, h_{abc}+\nonumber\\
&+\epsilon^{AB}t_{abA}(t_{BD}{}^{D}+z_{Bd}{}^{d})+\epsilon_{AB}t_{[b}{}^{dA}z^{B}{}_{a]d}+\epsilon^{AB}z_{Bd[a}t_{b]}{}^{d}{}_{A}+\nonumber\\
&-\frac{1}{2}{\rm e}^{2\phi}\sum\limits_{n=1/2}^{7/2}\frac{1}{(2n-1)!}r^{Ac_{1}...c_{2n-1}}r_{abAc_{1}...c_{2n-1}}+\nonumber\\
&-\frac{1}{4}\epsilon^{AB}{\rm e}^{2\phi}\sum\limits_{n=0}^{3}\frac{1}{(2n)!}r^{c_{1}...c_{2n}}r_{abABc_{1}...c_{2n}}+\nonumber\\
&-\frac{1}{4}\epsilon^{AB}{\rm e}^{2\phi}\sum\limits_{n=0}^{3}\frac{1}{(2n)!}r_{ab}{}^{c_{1}...c_{2n}}r_{ABc_{1}...c_{2n}}\,,
\end{align}
\begin{align}
\accentset{(-1)}{[C_{(2n-1)}]}_{Aa_{1}...a_{2n-2}}=&\nablaNRr{2n}^{b}{}_{bAa_{1}...a_{2n-2}}-\epsilon_{AB}\nablaNRr{2n-2}^{B}{}_{a_{1}...a_{2n-2}}+\nonumber\\
&+\frac{2n-1}{2}\epsilon_{AB}r_{[a_{1}...a_{2n-2}}\Big(z_{b]}{}^{Bb}+z^{bB}{}_{b]}\Big)-\frac{1}{2}\epsilon^{BC} t^{bc}{}_{B}r_{ACa_{1}...a_{2n-2}bc}+\nonumber\\
&+2t^{Bb}{}_{[B}r_{A]ba_{1}...a_{2n-2}}+\frac{1}{6}h^{bcd}r_{bcdAa_{1}...a_{2n-2}}-\frac{1}{2}\epsilon_{AB}h^{Bbc}r_{bca_{1}...a_{2n-2}}\,,\\
\nonumber\\
\accentset{(-2)}{[R_{(2n-1)+}]}_{a_{1}...a_{2n-1}}=&\epsilon^{AB}\nablaNRr{2n+2}^{b}{}_{bABa_{1}...a_{2n-1}}+2\nablaNRr{2n}^{A}{}_{Aa_{1}...a_{2n-1}}+\nonumber\\
&-2t^{AB}{}_{A}r_{Ba_{1}...a_{2n-1}}+h^{Abc}r_{Abca_{1}...a_{2n-1}}+\nonumber\\
&+2nr_{A[a_{1}...a_{2n-1}}(z^{Ab}{}_{b]}+z^{A}{}_{b]}{}^{b})+\epsilon_{AB}h^{ABb}r_{ba_{1}...a_{2n-1}}+\nonumber\\
&+\frac{1}{6}\epsilon^{AB}h^{bcd}r_{ABbcda_{1}...a_{2n-1}}-\epsilon^{AB}t^{Cb}{}_{C}r_{ABba_{1}...a_{2n-1}}+\nonumber\\
&-(2n-1)\epsilon^{AB}z_{AB[a_{1}}r_{a_{2}...a_{2n-1}]}\label{eq:PoissonRR}\,,\\
\nonumber\\
\accentset{(0)}{[R_{(2n-1)-}]}_{a_{1}...a_{2n-1}}=&4\nablaNRr{2n}^{b}{}_{ba_{1}...a_{2n-1}}+2\epsilon^{AB}t^{bc}{}_{A}r_{Bbca_{1}...a_{2n-1}}+\nonumber\\
&+\frac{2}{3}h^{bcd}r_{bcda_{1}...a_{2n-1}}\,,
\end{align}
\label{eq:EOMs}
\end{subequations}
where the sums over $n$ are to be understood as sums over the integers or half-integers, depending on the theory considered, the number appearing above each equation denotes the order of $\cc{}$ at which it appears (this includes the vielbein contraction of the flat indices so for example $\accentset{(0)}{[G]}_{\{AB\}}=\tau_{\mu\{A |}\tau_{\nu |B\}}\accentset{(-2)}{[G]}^{\mu\nu}$) and $\nablaNR(r_{(2n)})$ denote the covariant derivative of $r_{(2n)}$ with the connection $\GammaNR_{\mu\nu}^{\rho}$. An analogous notation is used for $\nablaNR(h)$. 

Among all the equations, a particular role is played by the Poisson equation, \autoref{eq:Poissoneq}, occurring at order $\cc{-2}$. The cancellation of the order $\cc{0}$ in the expansion of $[P_{+}]$ is related to the presence of an emergent local dilatation symmetry \cite{Bergshoeff:2021bmc, Bergshoeff:2024ipq}. The identification of \autoref{eq:Poissoneq}  with the generalization of the Poisson equation for Newton's potential in Newtonian gravity is validated by the presence of a term of the type
\begin{align}
         \epsilon^{A B}\tau^{\mu}{}_{A}\tau^{\nu}{}_{B}h^{\rho \sigma}
         \accentset{(nr)}{\nabla}_{\rho}h_{\sigma\mu\nu}\,,
\end{align}
that contains a contribution of the form
\begin{align}
         h^{\mu\nu}\partial_{\mu}\partial_{\nu}b_{AB}\,,
\end{align}
that can be identified with the transverse Laplacian acting on Newton's potential, $b_{AB}$. In particular, $b_{AB}$ has the right transformation properties to be recognized as Newton's potential; indeed, it transforms as
\begin{align}
\delta b_{AB}&=2\lambda_{[B}{}^{a}b_{A]a}-2\dil b_{AB}\,.
\end{align}
Interestingly, $k_{AB}$ in the type IIB theory shares analogous transformations,
\begin{align}
\delta k_{AB}&=2\lambda_{[B}{}^{a}k_{A]a}-2\dil k_{AB},
\end{align}
and \autoref{eq:PoissonRR} for $n=1/2$, $\accentset{(-2)}{[R_{(0)+}]}$, contains a Laplacian term of the form 
\begin{align}
         h^{\mu\nu}\partial_{\mu}\partial_{\nu}k_{AB}\,. 
\end{align}
The appearance of a second Poisson equation and another candidate for Newton's potential is due to the SL(2,$\mathbb{R}$) symmetry of electric type IIB \cite{Bergshoeff:2022iss, Bergshoeff:2023ogz}. See \autoref{sec:sl2} for further details.  It should be remarked that in the democratic formulation, the SL(2,$\mathbb{R}$) symmetry does not play the same role that covers in the electric theory since only the RR sector has been democratized (see \cite{Fernandez-Melgarejo:2023kwk} for a fully SL(2,$\mathbb{R}$) democratization of type IIB pseudoaction).

All of the equations except the NSNS Poisson, \autoref{eq:Poissoneq}, can be directly derived from the action \autoref{eq:NRaction}. 

\subsubsection{Multiplet Structure}
\label{subsec:Multiplet}
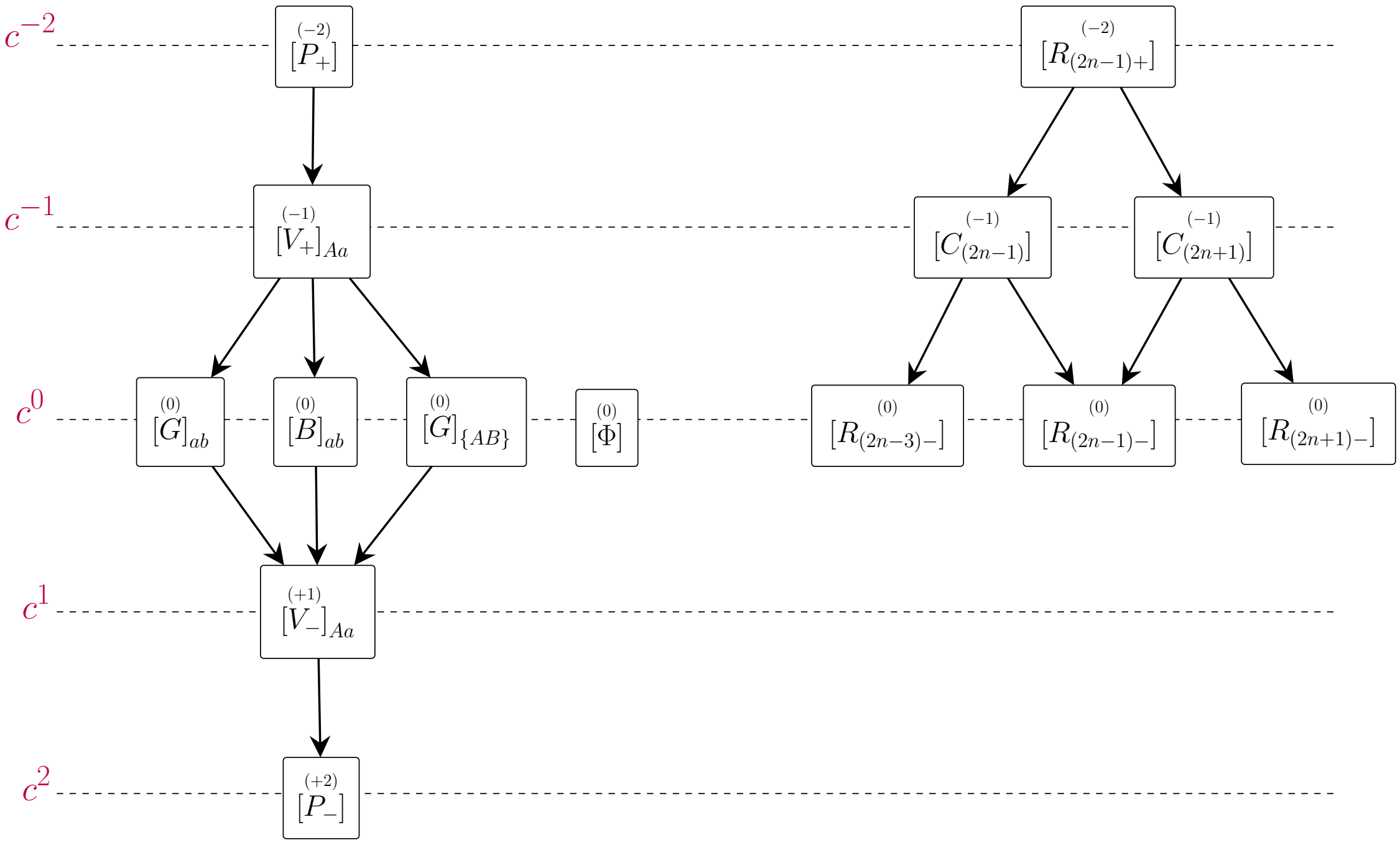
\begin{figure}[h!]
\centering
\vspace{0.4cm}
\resizebox{\textwidth}{!}{
\tikzset{every picture/.style={line width=0.75pt}} 
\begin{tikzpicture}[x=0.75pt,y=0.75pt,yscale=-1,xscale=1]
\draw  [dash pattern={on 4.5pt off 4.5pt}]  (60,160) -- (1260,160) ;
\draw  [dash pattern={on 4.5pt off 4.5pt}]  (60,330) -- (1260,330) ;
\draw  [dash pattern={on 4.5pt off 4.5pt}]  (60,510) -- (1260,510) ;
\draw  [dash pattern={on 4.5pt off 4.5pt}]  (60,690) -- (1260,690) ;
\draw  [dash pattern={on 4.5pt off 4.5pt}]  (60,860) -- (1260,860) ;
\draw  [fill={rgb, 255:red, 255; green, 255; blue, 255 }  ,fill opacity=1 ]  (264.6,126.2) .. controls (264.6,124.54) and (265.94,123.2) .. (267.6,123.2) -- (333.6,123.2) .. controls (335.26,123.2) and (336.6,124.54) .. (336.6,126.2) -- (336.6,196.2) .. controls (336.6,197.86) and (335.26,199.2) .. (333.6,199.2) -- (267.6,199.2) .. controls (265.94,199.2) and (264.6,197.86) .. (264.6,196.2) -- cycle  ;
\draw (300.6,161.2) node  [font=\huge]  {$\accentset{( -2)}{[ P_{+}]}$};
\draw  [fill={rgb, 255:red, 255; green, 255; blue, 255 }  ,fill opacity=1 ]  (244.1,293.7) .. controls (244.1,292.04) and (245.44,290.7) .. (247.1,290.7) -- (350.1,290.7) .. controls (351.76,290.7) and (353.1,292.04) .. (353.1,293.7) -- (353.1,374.7) .. controls (353.1,376.36) and (351.76,377.7) .. (350.1,377.7) -- (247.1,377.7) .. controls (245.44,377.7) and (244.1,376.36) .. (244.1,374.7) -- cycle  ;
\draw (298.6,334.2) node  [font=\huge]  {$\accentset{( -1)}{[ V_{+}]}_{Aa}$};
\draw  [fill={rgb, 255:red, 255; green, 255; blue, 255 }  ,fill opacity=1 ]  (387.2,473.87) .. controls (387.2,472.21) and (388.54,470.87) .. (390.2,470.87) -- (496.2,470.87) .. controls (497.86,470.87) and (499.2,472.21) .. (499.2,473.87) -- (499.2,550.87) .. controls (499.2,552.52) and (497.86,553.87) .. (496.2,553.87) -- (390.2,553.87) .. controls (388.54,553.87) and (387.2,552.52) .. (387.2,550.87) -- cycle  ;
\draw (443.2,512.37) node  [font=\huge]  {$\accentset{( 0)}{[ G]}_{\{AB\}}$};
\draw  [fill={rgb, 255:red, 255; green, 255; blue, 255 }  ,fill opacity=1 ]  (134.6,473.87) .. controls (134.6,472.21) and (135.94,470.87) .. (137.6,470.87) -- (213.6,470.87) .. controls (215.26,470.87) and (216.6,472.21) .. (216.6,473.87) -- (216.6,550.87) .. controls (216.6,552.52) and (215.26,553.87) .. (213.6,553.87) -- (137.6,553.87) .. controls (135.94,553.87) and (134.6,552.52) .. (134.6,550.87) -- cycle  ;
\draw (175.6,512.37) node  [font=\huge]  {$\accentset{( 0)}{[ G]}_{ab}$};
\draw  [fill={rgb, 255:red, 255; green, 255; blue, 255 }  ,fill opacity=1 ]  (262.9,473.87) .. controls (262.9,472.21) and (264.24,470.87) .. (265.9,470.87) -- (337.9,470.87) .. controls (339.56,470.87) and (340.9,472.21) .. (340.9,473.87) -- (340.9,550.87) .. controls (340.9,552.52) and (339.56,553.87) .. (337.9,553.87) -- (265.9,553.87) .. controls (264.24,553.87) and (262.9,552.52) .. (262.9,550.87) -- cycle  ;
\draw (301.9,512.37) node  [font=\huge]  {$\accentset{( 0)}{[ B]}_{ab}$};
\draw  [fill={rgb, 255:red, 255; green, 255; blue, 255 }  ,fill opacity=1 ]  (250.5,649.5) .. controls (250.5,647.84) and (251.84,646.5) .. (253.5,646.5) -- (354.5,646.5) .. controls (356.16,646.5) and (357.5,647.84) .. (357.5,649.5) -- (357.5,730.5) .. controls (357.5,732.16) and (356.16,733.5) .. (354.5,733.5) -- (253.5,733.5) .. controls (251.84,733.5) and (250.5,732.16) .. (250.5,730.5) -- cycle  ;
\draw (304,690) node  [font=\huge]  {$\accentset{( +1)}{[ V_{-}]}_{Aa}$};
\draw  [fill={rgb, 255:red, 255; green, 255; blue, 255}  ,fill opacity=1 ]  (271.77,829.2) .. controls (271.77,827.54) and (273.11,826.2) .. (274.77,826.2) -- (339.77,826.2) .. controls (341.42,826.2) and (342.77,827.54) .. (342.77,829.2) -- (342.77,899.2) .. controls (342.77,900.86) and (341.42,902.2) .. (339.77,902.2) -- (274.77,902.2) .. controls (273.11,902.2) and (271.77,900.86) .. (271.77,899.2) -- cycle  ;
\draw (307.27,864.2) node  [font=\huge]  {$\accentset{( +2)}{[ P_{-}]}$};
\draw  [fill={rgb, 255:red, 255; green, 255; blue, 255}  ,fill opacity=1 ]  (545.5,484.87) .. controls (545.5,483.21) and (546.84,481.87) .. (548.5,481.87) -- (600.5,481.87) .. controls (602.16,481.87) and (603.5,483.21) .. (603.5,484.87) -- (603.5,550.87) .. controls (603.5,552.52) and (602.16,553.87) .. (600.5,553.87) -- (548.5,553.87) .. controls (546.84,553.87) and (545.5,552.52) .. (545.5,550.87) -- cycle  ;
\draw (574.5,517.87) node  [font=\huge]  {$\accentset{( 0)}{[ \Phi ]}$};
\draw  [fill={rgb, 255:red, 255; green, 255; blue, 255}  ,fill opacity=1 ]  (962,126.2) .. controls (962,124.54) and (963.34,123.2) .. (965,123.2) -- (1103,123.2) .. controls (1104.66,123.2) and (1106,124.54) .. (1106,126.2) -- (1106,196.2) .. controls (1106,197.86) and (1104.66,199.2) .. (1103,199.2) -- (965,199.2) .. controls (963.34,199.2) and (962,197.86) .. (962,196.2) -- cycle  ;
\draw (1034,161.2) node  [font=\huge]  {$\accentset{( -2)}{[ R_{( 2n-1) +}]}$};
\draw  [fill={rgb, 255:red, 255; green, 255; blue, 255 }  ,fill opacity=1 ]  (862,304.7) .. controls (862,303.04) and (863.34,301.7) .. (865,301.7) -- (987,301.7) .. controls (988.66,301.7) and (990,303.04) .. (990,304.7) -- (990,374.7) .. controls (990,376.36) and (988.66,377.7) .. (987,377.7) -- (865,377.7) .. controls (863.34,377.7) and (862,376.36) .. (862,374.7) -- cycle  ;
\draw (926,339.7) node  [font=\huge]  {$\accentset{( -1)}{[ C_{( 2n-1)}]}$};
\draw  [fill={white},fill opacity=1 ]  (1068,304.7) .. controls (1068,303.04) and (1069.34,301.7) .. (1071,301.7) -- (1195,301.7) .. controls (1196.66,301.7) and (1198,303.04) .. (1198,304.7) -- (1198,374.7) .. controls (1198,376.36) and (1196.66,377.7) .. (1195,377.7) -- (1071,377.7) .. controls (1069.34,377.7) and (1068,376.36) .. (1068,374.7) -- cycle  ;
\draw (1133,339.7) node  [font=\huge]  {$\accentset{( -1)}{[ C_{( 2n+1)}]}$};
\draw  [fill={white}  ,fill opacity=1 ]  (766,480.87) .. controls (766,479.21) and (767.34,477.87) .. (769,477.87) -- (905,477.87) .. controls (906.66,477.87) and (908,479.21) .. (908,480.87) -- (908,550.87) .. controls (908,552.52) and (906.66,553.87) .. (905,553.87) -- (769,553.87) .. controls (767.34,553.87) and (766,552.52) .. (766,550.87) -- cycle  ;
\draw (837,515.87) node  [font=\huge]  {$\accentset{( 0)}{[ R_{( 2n-3) -}]}$};
\draw  [fill={white}  ,fill opacity=1 ]  (964,480.87) .. controls (964,479.21) and (965.34,477.87) .. (967,477.87) -- (1103,477.87) .. controls (1104.66,477.87) and (1106,479.21) .. (1106,480.87) -- (1106,550.87) .. controls (1106,552.52) and (1104.66,553.87) .. (1103,553.87) -- (967,553.87) .. controls (965.34,553.87) and (964,552.52) .. (964,550.87) -- cycle  ;
\draw (1035,515.87) node  [font=\huge]  {$\accentset{( 0)}{[ R_{( 2n-1) -}]}$};
\draw  [fill={rgb, 255:red, 255; green, 255; blue, 255}  ,fill opacity=1 ]  (1168,479) .. controls (1168,477.34) and (1169.34,476) .. (1171,476) -- (1309,476) .. controls (1310.66,476) and (1312,477.34) .. (1312,479) -- (1312,549) .. controls (1312,550.66) and (1310.66,552) .. (1309,552) -- (1171,552) .. controls (1169.34,552) and (1168,550.66) .. (1168,549) -- cycle  ;
\draw (1240,514) node  [font=\huge]  {$\accentset{( 0)}{[ R_{( 2n+1) -}]}$};
\draw (35,145.5) node  [font=\Huge] [align=left] {$\displaystyle \cc{-2}$};
\draw (35,497.5) node  [font=\Huge] [align=left] {$\displaystyle \cc{0}$};
\draw (35,316.5) node  [font=\Huge] [align=left] {$\displaystyle \cc{-1}$};
\draw (41,680.5) node  [font=\Huge] [align=left] {$\displaystyle \cc{1}$};
\draw (41,850.5) node  [font=\Huge] [align=left] {$\displaystyle \cc{2}$};
\draw [line width=1.5]    (300.16,199.2) -- (299.15,286.7) ;
\draw [shift={(299.1,290.7)}, rotate = 270.66] [fill={rgb, 255:red, 0; green, 0; blue, 0 }  ][line width=0.08]  [draw opacity=0] (20.36,-9.78) -- (0,0) -- (20.36,9.78) -- (13.52,0) -- cycle    ;
\draw [line width=1.5]    (268.57,377.7) -- (206.52,467.57) ;
\draw [shift={(204.25,470.87)}, rotate = 304.62] [fill={rgb, 255:red, 0; green, 0; blue, 0 }  ][line width=0.08]  [draw opacity=0] (20.36,-9.78) -- (0,0) -- (20.36,9.78) -- (13.52,0) -- cycle    ;
\draw [line width=1.5]    (333.9,377.7) -- (407,467.76) ;
\draw [shift={(409.52,470.87)}, rotate = 230.94] [fill={rgb, 255:red, 0; green, 0; blue, 0 }  ][line width=0.08]  [draw opacity=0] (20.36,-9.78) -- (0,0) -- (20.36,9.78) -- (13.52,0) -- cycle    ;
\draw [line width=1.5]    (299.41,377.7) -- (301.06,466.87) ;
\draw [shift={(301.13,470.87)}, rotate = 268.94] [fill={rgb, 255:red, 0; green, 0; blue, 0 }  ][line width=0.08]  [draw opacity=0] (20.36,-9.78) -- (0,0) -- (20.36,9.78) -- (13.52,0) -- cycle    ;
\draw [line width=1.5]    (205.6,553.87) -- (270.21,643.26) ;
\draw [shift={(272.56,646.5)}, rotate = 234.14] [fill={rgb, 255:red, 0; green, 0; blue, 0 }  ][line width=0.08]  [draw opacity=0] (20.36,-9.78) -- (0,0) -- (20.36,9.78) -- (13.52,0) -- cycle    ;
\draw [line width=1.5]    (302.39,553.87) -- (303.44,642.5) ;
\draw [shift={(303.49,646.5)}, rotate = 269.32] [fill={rgb, 255:red, 0; green, 0; blue, 0 }  ][line width=0.08]  [draw opacity=0] (20.36,-9.78) -- (0,0) -- (20.36,9.78) -- (13.52,0) -- cycle    ;
\draw [line width=1.5]    (410.68,553.87) -- (340.56,643.35) ;
\draw [shift={(338.09,646.5)}, rotate = 308.08] [fill={rgb, 255:red, 0; green, 0; blue, 0 }  ][line width=0.08]  [draw opacity=0] (20.36,-9.78) -- (0,0) -- (20.36,9.78) -- (13.52,0) -- cycle    ;
\draw [line width=1.5]    (304.82,733.5) -- (306.48,822.2) ;
\draw [shift={(306.55,826.2)}, rotate = 268.93] [fill={rgb, 255:red, 0; green, 0; blue, 0 }  ][line width=0.08]  [draw opacity=0] (20.36,-9.78) -- (0,0) -- (20.36,9.78) -- (13.52,0) -- cycle    ;
\draw [line width=1.5]    (1011.01,199.2) -- (951.06,298.28) ;
\draw [shift={(948.99,301.7)}, rotate = 301.18] [fill={rgb, 255:red, 0; green, 0; blue, 0 }  ][line width=0.08]  [draw opacity=0] (20.36,-9.78) -- (0,0) -- (20.36,9.78) -- (13.52,0) -- cycle    ;
\draw [line width=1.5]    (1055.08,199.2) -- (1109.98,298.2) ;
\draw [shift={(1111.92,301.7)}, rotate = 240.99] [fill={rgb, 255:red, 0; green, 0; blue, 0 }  ][line width=0.08]  [draw opacity=0] (20.36,-9.78) -- (0,0) -- (20.36,9.78) -- (13.52,0) -- cycle    ;
\draw [line width=1.5]    (906.8,377.7) -- (858,474.3) ;
\draw [shift={(856.2,477.87)}, rotate = 296.8] [fill={rgb, 255:red, 0; green, 0; blue, 0 }  ][line width=0.08]  [draw opacity=0] (20.36,-9.78) -- (0,0) -- (20.36,9.78) -- (13.52,0) -- cycle    ;
\draw [line width=1.5]    (949.51,377.7) -- (1009.38,474.47) ;
\draw [shift={(1011.49,477.87)}, rotate = 238.25] [fill={rgb, 255:red, 0; green, 0; blue, 0 }  ][line width=0.08]  [draw opacity=0] (20.36,-9.78) -- (0,0) -- (20.36,9.78) -- (13.52,0) -- cycle    ;
\draw [line width=1.5]    (1111.86,377.7) -- (1058.08,474.37) ;
\draw [shift={(1056.14,477.87)}, rotate = 299.09] [fill={rgb, 255:red, 0; green, 0; blue, 0 }  ][line width=0.08]  [draw opacity=0] (20.36,-9.78) -- (0,0) -- (20.36,9.78) -- (13.52,0) -- cycle    ;
\draw [line width=1.5]    (1156.33,377.7) -- (1214.58,472.59) ;
\draw [shift={(1216.67,476)}, rotate = 238.45] [fill={rgb, 255:red, 0; green, 0; blue, 0 }  ][line width=0.08]  [draw opacity=0] (20.36,-9.78) -- (0,0) -- (20.36,9.78) -- (13.52,0) -- cycle    ;
\end{tikzpicture}
}
\vspace{0.4cm}
\caption{The diagrams show how the NR EOMs transform under boost. In particular, arrows point toward EOMs appearing on the right-hand side of the boost transformation of the equation they depart from. The two Poisson equations constitute the lowest-order equations in terms of $\cc{}$ power. They represent the highest weights of the representation. The diagrams show the reducible, indecomposable nature of the representation. The EOMs for the NSNS and the RR fields belong to two disjoint branches of the diagram. This implies they are not connected by the stringy Newton-Cartan transformations; however, they could be related by SL(2,$\mathbb{R}$) transformations.} 
\label{fig:EOMs-hierarchy}
\end{figure}

In this subsection, we study the structure of the representation defined by the NR EOMs, focusing on the boosts. Under the Galilean boost, the NR equations transform as:
\begin{subequations}
\begin{align}
\delta \accentset{(+2)}{[P_{-}]}&=0\,,\\
    \delta \accentset{(-2)}{[P_{+}]}&=2\lambda^{Aa}\accentset{(-1)}{[V_{+}]}_{Aa}\,,\\
\delta \accentset{(+1)}{[V_{-}]}_{Aa}&=-\frac{1}{2}\lambda_{Aa}\accentset{(+2)}{[P_{-}]}\,,\\
    \delta \accentset{(-1)}{[V_{+}]}_{Aa}&=
    \lambda_{A}{}^{b}\accentset{(0)}{[G]}_{ab}-\frac{1}{2}\epsilon_{AB}\lambda^{Bb}\accentset{(0)}{[B]}_{ab}+\lambda_{a}{}^{B}\accentset{(0)}{[G]}_{\{AB\}}\,,\\
\delta \accentset{(0)}{[\Phi]}&=0\,,\\
    \delta \accentset{(0)}{[G]}_{ab}&=\accentset{(+1)}{[V_{-}]}_{A(a}\lambda_{b)}{}^{A}\,,\\
\delta \accentset{(0)}{[G]}_{\{AB\}}&= \lambda_{\{A}{}^{a}\accentset{(+1)}{[V_{-}]}_{B\}a}\,,\\
    \delta \accentset{(0)}{[B]}_{ab}&=2\accentset{(+1)}{[V_{-}]}_{B[a}\lambda_{b]A}\epsilon^{AB}\,,\\
\delta \accentset{(0)}{[R_{(2n-1)-}]}_{a_{1}...a_{2n-1}}&=0\,,\\
    \delta \accentset{(-2)}{[R_{(2n-1)+}]}_{a_{1}...a_{2n-1}}&=
    2(2n-1)(-)^{2n}\lambda_{[a_{1}}{}^{A}\accentset{(-1)}{[C_{(2n-1)}]}_{a_{2}...a_{2n-1}]A}+\nonumber\\
    &+ 2\epsilon^{AB}\lambda_{A}{}^{a_{2n}}\accentset{(-1)}{[C_{(2n+1)}]}_{a_{1}...a_{2n}B}\,,\\
\delta \accentset{(-1)}{[C_{(2n-1)}]}_{Aa_{1}...a_{2n-2}}&=\frac{(-)^{2n}}{4}\lambda_{A}{}^{a_{2n-1}}\accentset{(0)}{[R_{(2n-1)-}]}_{a_{1}...a_{2n-1}}+\nonumber\\
&+\frac{2n-2}{4}\epsilon_{AB}\lambda_{[a_{1}}{}^{B} \accentset{(0)}{[R_{(2n-3)-}]}_{a_{2}...a_{2n-2}]}\,.
\end{align}
\label{eq: multiplet structure}
\end{subequations}
The structure of the representation is depicted in \autoref{fig:EOMs-hierarchy}.

\FloatBarrier

\subsection{Electric-Magnetic Dualities}
\label{subsec:hodge-duality}
The electric-magnetic duality relations constitute one fundamental piece of the democratic formulation of type II theories, since their use inside the EOMs allows one to recover the field equations of the usual formulation of type IIA and IIB gravity. For this reason, after having discussed the NR limit of transformation rules and EOMs, to complete the limit of the democratic formulation of type II theories, we cannot exempt ourselves from inspecting the NR limit of the duality relations. This subsection is devoted to this aim. We consider the duality relations on the field strength $G_{(2n)}$ written in flat components
\begin{align}
G_{\hat{A}_{1}...\hat{A}_{2n}}&=(-)^{[n]}\frac{w}{(10-2n)!}\epsilon_{\hat{A}_{1}...\hat{A}_{2n}\hat{B}_{1}...\hat{B}_{10-2n}}G^{\hat{B}_{1}...\hat{B}_{10-2n}}\label{eq:Hodgeduality}
\end{align}
where $[n]$ denotes the integer part of $n$ and $w=\pm 1$ to select the sign of the duality relations. The relation is valid for $2n \leqslant 5$. The limit procedure of these relations follows the same principles used to study the limit of the equations of motion. We start by decomposing the flat index into its longitudinal and transverse components. We have
\begin{subequations}
\begin{align}
G_{a_{1}...a_{2n}}&=(-)^{[n]}\frac{w}{2\,(8-2n)!}\epsilon_{ABa_{1}...a_{2n}b_{1}...b_{8-2n}}G^{ABb_{1}...b_{8-2n}}\,,\label{eq:dualityRelt}\\
G_{Aa_{1}...a_{2n-1}}&=(-)^{[n]}\frac{w}{(9-2n)!}\epsilon_{Aa_{1}...a_{2n-1}Bb_{1}...b_{9-2n}}G^{Bb_{1}...b_{9-2n}}\,,\\
G_{ABa_{1}...a_{2n-2}}&=(-)^{[n]}\frac{w}{(10-2n)!}\epsilon_{ABa_{1}...a_{2n-2}b_{1}...b_{10-2n}}G^{b_{1}...b_{10-2n}}\,.
\end{align}\label{eq:dualityRel}
\end{subequations}
The first two are valid for $2n\leqslant 5$ while the third for $2n\leqslant 4$. We use \autoref{eq:expansionG} noticing that $G_{ABa_{1}...a_{2n}}$ has two orders. Taking the limit of the relations \autoref{eq:dualityRel}, we get 
\begin{subequations}
\begin{align}
r_{a_{1}...a_{2n}}&=(-)^{[n]+1}\frac{w}{(8-2n)!}\epsilon_{a_{1}...a_{2n}b_{1}...b_{8-2n}}r^{b_{1}...b_{8-2n}}\,,\\
r_{Aa_{1}...a_{2n-1}}&=(-)^{[n]}\frac{w}{(9-2n)!}\epsilon_{Aa_{1}...a_{2n-1}Bb_{1}...b_{9-2n}}r^{Bb_{1}...b_{9-2n}}\,.
\end{align}
\end{subequations}
In the limit, we have lost some information since the component $r_{ABa_{1}...a_{2n}}$ is no longer there. This is identical to the situation we encountered with the EOMs, thus, before performing the limit, we should be sure to combine the relations in a way to minimize the loss of information. For this reason, we can consider the duality of the combination 
\begin{align}
G_{ABa_{1}...a_{2n}}-\epsilon_{AB}G_{a_{1}...a_{2n}}
\end{align}
where  $2n\leqslant 2$, that reads  
\begin{align}
&G_{ABa_{1}...a_{2n}}-\epsilon_{AB}G_{a_{1}...a_{2n}}=\nonumber\\
&=(-)^{[n+1]}\frac{w}{(8-2n)!}\epsilon_{ABa_{1}...a_{2n}b_{1}...b_{8-2n}}G^{b_{1}...b_{8-2n}}+\nonumber\\
&-(-)^{[n]}\epsilon_{AB}\frac{w}{2(8-2n)!}\epsilon_{CDa_{1}...a_{2n}b_{1}...b_{8-2n}}G^{CDb_{1}...b_{8-2n}}=\nonumber\\
&=\frac{w}{(8-2n)!}\epsilon_{a_{1}...a_{2n}b_{1}...b_{8-2n}}\Big[(-)^{[n+1]}\epsilon_{AB}G^{b_{1}...b_{8-2n}}+ (-)^{[n]} G_{AB}{}^{b_{1}...b_{8-2n}}\Big] \,.
\end{align}
Expanding both sides of the relations, we have
\begin{align}
\frac{1}{\cc{2}}r_{ABa_{1}...a_{2n}}&=\frac{w}{(8-2n)!}\epsilon_{a_{1}...a_{2n}b_{1}...b_{8-2n}}\Big[((-)^{[n+1]}+(-)^{[n]})\epsilon_{AB}r^{b_{1}...b_{8-2n}}+\nonumber\\
&+(-)^{[n]}\frac{1}{\cc{2}}r_{AB}{}^{b_{1}...b_{8-2n}}\Big] \,.
\end{align}
Using $[n+1]=[n]+1$ and taking the limit
\begin{align}
r_{ABa_{1}...a_{2n}}&=(-)^{[n]}\frac{w}{(8-2n)!}\epsilon_{a_{1}...a_{2n}b_{1}...b_{8-2n}}r_{AB}{}^{b_{1}...b_{8-2n}}\,.\label{eq:dualityAB}
\end{align}
This is valid for $2n\leqslant 2$. To extend this result further, we should derive the duality for $G_{ABa_{1}...a_{2n}}$ for $2< 2n\leqslant 4$ (that is for $n=3/2,2$). Using \autoref{eq:dualityRelt} and acting on it with the Levi-Civita symbol, we get
\begin{align}
G_{ABa_{1}...a_{8-2n}}&=(-)^{[n]+2n+1}\frac{w}{(2n)!}\epsilon_{ABa_{1}...a_{8-2n}b_{1}...b_{2n}}G^{b_{1}...b_{2n}}\,,
\end{align}
that is 
\begin{align}
G_{ABa_{1}...a_{2n}}&=(-)^{[4-n]+2n+1}\frac{w}{(8-2n)!}\epsilon_{ABa_{1}...a_{2n}b_{1}...b_{8-2n}}G^{b_{1}...b_{8-2n}}\,,
\end{align}
valid for $2< 2n\leqslant 4$. Repeating the same procedure done above, we get a term of the type 
\begin{align}
(-)^{[4-n]+2n+1}+(-)^{[n]}
\end{align}
that vanishes for both the values in the interval $n=3/2,2$, leaving us with the same results as before; this implies \autoref{eq:dualityAB} is valid for $2n\leqslant 4$. Thus, the full set of NR duality relations is
\begin{subequations}
\begin{align}
r_{a_{1}...a_{2n}}&=(-)^{[n]+1}\frac{w}{(8-2n)!}\epsilon_{a_{1}...a_{2n}b_{1}...b_{8-2n}}r^{b_{1}...b_{8-2n}}&&\text{for}\quad 2n\leqslant 5\,,\\
r_{Aa_{1}...a_{2n-1}}&=(-)^{[n]+2n-1}\frac{w}{(9-2n)!}\epsilon_{ABa_{1}...a_{2n-1}b_{1}...b_{9-2n}}r^{Bb_{1}...b_{9-2n}}&&\text{for}\quad 2n\leqslant 5\,,\label{eq:NRDuality1k}\\
r_{ABa_{1}...a_{2n}}&=(-)^{[n]}\frac{w}{(8-2n)!}\epsilon_{a_{1}...a_{2n}b_{1}...b_{8-2n}}r_{AB}{}^{b_{1}...b_{8-2n}}&&\text{for}\quad 2n\leqslant 4\,.
\end{align}\label{eq:dualityrel}
\end{subequations}
\hspace{-1.8mm}The validity of the relations above can be extended to any $n$, considering $[n]$ the floor function. So far, we have obtained the NR version of the three pillars of the democratic formulation, the symmetries, the EOMs and the duality relations. These define the NR type II theories in the democratic formulation.

\subsubsection{The Electric Theory}
From the democratic formulation of type II theories, the usual type IIA and IIB equations can be recovered using the Hodge duality in the equations of motion to remove the higher-rank field strength. To emphasize the difference with the democratic formulation, we refer to those theories as the {\it electric} theories.  Having obtained all the ingredients of the NR democratic type II theories, we can study how these can be reduced to their electric version. Furthermore, to shed further light on the role played by the democratic formulation in taking the NR limit, we can also   
compare the NR limit of the EOMs in the democratic formulation with the same procedure carried out in the electric theory. \\

To derive the NR electric type II theories from the NR democratic one, we proceed as in the relativistic case, by using the duality relations \autoref{eq:dualityrel}, in the EOMs \autoref{eq:EOMs} to remove the magnetic field strength. We report here only the RR part of the electric NSNS EOMs, being the NSNS contribution unmodified with respect to \autoref{eq:EOMs},
\begin{subequations}
\begin{align}
\accentset{(+2)}{[P_{-}]}\bigg|_{RR}&={\rm e}^{2\phi}\bigg(\sum\limits_{n=0}^{3/2}\frac{2}{(2n)!}\, r_{a_{1}...a_{2n}} r^{a_{1}...a_{2n}}+\frac{1}{4!}\, r_{a_{1}...a_{4}} r^{a_{1}...a_{4}}
\bigg)\,,\\
\nonumber\\
\accentset{(-2)}{[P_{+}]}\bigg|_{RR}&=-\frac{1}{4}{\rm e}^{2\phi}\sum\limits_{n=1}^{5/2}\frac{1}{(2n-2)!}r_{ABa_{1}...a_{2n-2}}r^{ABa_{1}...a_{2n-2}}+\nonumber\\
&-{\rm e}^{2\phi}\frac{1}{8\cdot 4!}r_{ABa_{1}...a_{4}}r^{ABa_{1}...a_{4}}\,,\\
\nonumber\\
\accentset{(-1)}{[V_{+}]}_{Aa}\bigg|_{RR}&=-\frac{1}{2}{\rm e}^{2\phi}\sum\limits_{n=0}^{3/2}\frac{1}{(2n)!}r_{a}{}^{Bb_{1}...b_{2n}}r_{ABb_{1}...b_{2n}}+\nonumber\\
&+\frac{1}{2}{\rm e}^{2\phi}\epsilon_{A}{}^{B}\sum\limits_{n=1/2}^{2}\frac{1}{(2n-1)!}r^{Cb_{1}...b_{2n-1}}r_{aBCb_{1}...b_{2n-1}}\,,\\
\nonumber\\
\accentset{(+1)}{[V_{-}]}_{Aa}\bigg|_{RR}&=-{\rm e}^{2\phi}\sum\limits_{n=1/2}^{2}\frac{1}{(2n-1)!}r_{a}{}^{b_{1}...b_{2n-1}}r_{Ab_{1}...b_{2n-1}}+\nonumber\\
&-{\rm e}^{2\phi}\sum\limits_{n=0}^{3/2}\frac{1}{(2n)!}\epsilon_{A}{}^{B}r^{b_{1}...b_{2n}}r_{aBb_{1}...b_{2n}}\,,\\
\nonumber\\
\accentset{(0)}{[\Phi]}\bigg|_{RR}&=0\,,\\
\nonumber\\
\accentset{(0)}{[G]}_{ab}\bigg|_{RR}&=-\frac{1}{4}{\rm e}^{2\phi}\bigg(\sum\limits_{n=0}^{1}\frac{2}{(2n)!}r_{a}{}^{Ac_{1}...c_{2n}}r_{bAc_{1}...c_{2n}}+\frac{1}{3!}r_{a}{}^{Ac_{1}c_{2}c_{3}}r_{bAc_{1}c_{2}c_{3}}\bigg)+\nonumber\\
&-\frac{1}{4}\epsilon^{AB}{\rm e}^{2\phi}\bigg(\sum\limits_{n=1/2}^{3/2}\frac{2}{(2n-1)!}r_{(a}{}^{c_{1}...c_{2n-1}}r_{b)ABc_{1}...c_{2n-1}}+\frac{1}{3!}r_{(a}{}^{c_{1}c_{2}c_{3}}r_{b)ABc_{1}c_{2}c_{3}}\bigg)+\nonumber\\
&+\frac{1}{4}\delta_{ab}{\rm e}^{2\phi}\sum\limits_{n=1/2}^{2}\frac{1}{(2n-1)!}r^{Aa_{1}...a_{2n-1}}r_{Aa_{1}...a_{2n-1}}+\nonumber\\
&+\frac{1}{4}\delta_{ab}\epsilon^{AB}{\rm e}^{2\phi}\sum\limits_{n=0}^{3/2}\frac{1}{(2n)!}r^{a_{1}...a_{2n}}r_{ABa_{1}...a_{2n}}\,,\\
\nonumber\\
\accentset{(0)}{[G]}_{\{AB\}}\bigg|_{RR}&=-\frac{1}{4}{\rm e}^{2\phi}\bigg(\sum\limits_{n=1/2}^{2}\frac{2}{(2n-1)!}r_{\{A}{}^{b_{1}...b_{2n-1}}r_{B\}b_{1}...b_{2n-1}}+\frac{1}{4!}r_{\{A}{}^{b_{1}...b_{4}}r_{B\}b_{1}...b_{4}}\bigg)\,,\\
\nonumber\\
\accentset{(0)}{[B]}_{ab}\bigg|_{RR}&=-\frac{1}{2}{\rm e}^{2\phi}\bigg(\sum\limits_{n=1/2}^{3/2}\frac{2}{(2n-1)!}r^{Ac_{1}...c_{2n-1}}r_{abAc_{1}...c_{2n-1}}+\nonumber\\
&+\frac{w}{3!3!}\epsilon_{ABabc_{1}c_{2}c_{3}d_{1}d_{2}d_{3}} r^{Ac_{1}c_{2}c_{3}}r^{Bd_{1}d_{2}d_{3}}\bigg)+\nonumber\\
&-\frac{1}{4}\epsilon^{AB}{\rm e}^{2\phi}\bigg(\sum\limits_{n=0}^{1}\frac{2}{(2n)!}r^{c_{1}...c_{2n}}r_{abABc_{1}...c_{2n}}\bigg)+\nonumber\\
&-\frac{1}{4}\epsilon^{AB}{\rm e}^{2\phi}\bigg(\sum\limits_{n=0}^{1}\frac{2}{(2n)!}r_{ab}{}^{c_{1}...c_{2n}}r_{ABc_{1}...c_{2n}}+\nonumber\\
&+\frac{2w}{3!3!}\epsilon_{abc_{1}c_{2}c_{3}d_{1}d_{2}d_{3}}  r^{c_{1}c_{2}c_{3}}r_{AB}{}^{d_{1}d_{2}d_{3}}\bigg)\,,\\
\nonumber\\
\accentset{(-1)}{[C_{(2n-1)}]}_{Aa_{1}...a_{2n-2}}=&\partial^{b}r_{bAa_{1}...a_{2n-2}}-\epsilon_{AB}\partial^{B}r_{a_{1}...a_{2n-2}}+\nonumber\\
&+(2n-1)\epsilon_{AB}\accentset{(el)}{r}_{[a_{1}...a_{2n-2}}z^{bB}{}_{b]}-n\, \accentset{(el)}{r}_{A[ba_{1}...a_{2n-2}}z^{bc}{}_{c]}+\nonumber\\
&-\frac{1}{2}\epsilon^{BC} t^{bc}{}_{B}\accentset{(el)}{r}_{ACa_{1}...a_{2n-2}bc}+2t^{Bb}{}_{[B}\accentset{(el)}{r}_{A]ba_{1}...a_{2n-2}}+\nonumber\\
&+\frac{1}{6}h^{bcd}\,\,\accentset{(el)}{r}_{bcdAa_{1}...a_{2n-2}}-\frac{1}{2}\epsilon_{AB}h^{Bbc}\,\,\accentset{(el)}{r}_{bca_{1}...a_{2n-2}}\,,
\qquad \text{for } n\leqslant 5/2\,,\\
\nonumber\\
\accentset{(-2)}{[R_{(2n-1)+}]}_{a_{1}...a_{2n-1}}=&\epsilon^{AB}\partial^{b}r_{bABa_{1}...a_{2n-1}}+2\partial^{A}r_{Aa_{1}...a_{2n-1}}+\nonumber\\
&+4n\, \accentset{(el)}{r}_{A[a_{1}...a_{2n-1}}z^{Ab}{}_{b]}-(2n-1)\epsilon^{AB}z_{AB[a_{1}}\accentset{(el)}{r}_{a_{2}...a_{2n-1}]}+\nonumber\\
&+\frac{2n+1}{2}\epsilon^{AB}\,\accentset{(el)}{r}_{AB[ba_{1}...a_{2n-1}}z^{bc}{}_{c]}+\nonumber\\
&-2t^{AB}{}_{A}\accentset{(el)}{r}_{Ba_{1}...a_{2n-1}}+h^{Abc}\,\,\accentset{(el)}{r}_{Abca_{1}...a_{2n-1}}+\epsilon_{AB}h^{ABb}\,\,\accentset{(el)}{r}_{ba_{1}...a_{2n-1}}+\nonumber\\
&+\frac{1}{6}\epsilon^{AB}h^{bcd}\,\,\accentset{(el)}{r}_{ABbcda_{1}...a_{2n-1}}-\epsilon^{AB}t^{Cb}{}_{C}\accentset{(el)}{r}_{ABba_{1}...a_{2n-1}}\,,\qquad \text{for } n\leqslant 2\,,\\
\nonumber\\
\accentset{(0)}{[R_{(2n-1)-}]}_{a_{1}...a_{2n-1}}=&4\partial^{b}r_{ba_{1}...a_{2n-1}}+2(2n+1)\accentset{(el)}{r}_{[ba_{1}a_{2}...a_{2n-1}}z^{bc}{}_{c]}+2\epsilon^{AB}t^{bc}{}_{A}\accentset{(el)}{r}_{Bbca_{1}...a_{2n-1}}+\nonumber\\
&+\frac{2}{3}h^{bcd}\,\,\accentset{(el)}{r}_{bcda_{1}...a_{2n-1}}\,,\qquad \text{for } n\leqslant 5/2\,,
\end{align}\label{eq:NRElectrictEOMs}
\end{subequations}
where $\accentset{(el)}{r}_{(k|2n-k)}$ is defined to be the form of lowest rank between $r_{(k|2n-k)}$ and its dualization via \autoref{eq:dualityrel}. Full dualization of the RR equations leads to identically satisfied Bianchi identities. 

It is remarkable that the electric NR type IIA theory still contains some components of the 6-form field strength, $r_{ABa_{1}...a_{4}}$. This is because the NR duality relations \autoref{eq:dualityrel} cannot remove it. Although this field comes from the relativistic 6-form, the components that survive in the electric type IIA theory correspond to a 4-form in the transverse space. This serves as the auxiliary field used in \cite{Blair:2021waq, Bergshoeff:2024nin} to take the limit in the eleven-dimensional theory. 

\paragraph{Electric vs NR Limit}
To gain further insights into the role played by the democratic formulation, it is useful to briefly evaluate the commutativity of the NR limit with the reduction to the electric EOMs. We have already studied the case in which one takes the limit in the democratic formulation and then reduces to the electric theory via the NR duality relations; now we can contrast this with the limit of the relativistic electric EOMs. As a first step, we thus derive the relativistic EOMs of the electric type IIA and IIB theories by using \autoref{eq:Hodgeduality} in \autoref{eq:RelEOM} to remove the field strength with rank equal to or higher than six. We get:
\begin{subequations}
\begin{align}
[G]^{\mu\nu}&=R^{\mu\nu}-\frac{1}{4}H^{\mu}{}_{\rho_{1}\rho_{2}}H^{\nu\rho_{1}\rho_{2}}+2 \nabla^{\mu}\partial^{\nu}\Phi+\nonumber\\
&+\frac{1}{4}{\rm e}^{2\Phi}g^{\mu\nu} \sum\limits_{n=0}^{2} G_{(2n)} \cdot G_{(2n)}+\nonumber\\
&-\frac{1}{4}{\rm e}^{2\Phi}\bigg( \sum\limits_{n=1/2}^{2} \frac{2}{(2n-1)!} G^{\mu}{}_{\rho_{1}...\rho_{2n-1}} G^{\nu \rho_{1}...\rho_{2n-1}}+\frac{1}{4!} G^{(+)\mu}{}_{\rho_{1}...\rho_{4}} G^{(+)\nu \rho_{1}...\rho_{4}}\bigg)\,,\label{eq:RelGElectric}\\
\nonumber\\
[\Phi]&=\frac{1}{2}{\rm R}-\frac{1}{4\cdot 3!}H_{\mu\nu\rho}H^{\mu\nu\rho}+2\nabla_{\mu}\partial^{\mu}\Phi-2 \partial_{\mu}\Phi\partial^{\mu}\Phi\,,\\
\nonumber\\
[B]^{\mu\nu}&=\nabla_{\rho}H^{\rho\mu\nu}-2\partial_{\rho}\Phi\, H^{\rho\mu\nu}+\nonumber\\
&-\frac{1}{2}{\rm e}^{2\Phi}\bigg(\sum\limits_{n=1}^{2}\frac{2}{(2n-2)!}G^{\mu\nu\rho_{1}...\rho_{2n-2}}G_{\rho_{1}...\rho_{2n-2}}+\frac{1}{3}G^{(+)\mu\nu\rho_{1}\rho_{2}\rho_{3}}G_{\rho_{1}\rho_{2}\rho_{3}}+\nonumber\\
&-\frac{w}{(4!)^2}E^{\mu}{}_{\hat{A}}E^{\nu}{}_{\hat{B}}\epsilon^{\hat{A}\hat{B}\hat{C}_{1}...\hat{C}_{4}\hat{D}_{1}...\hat{D}_{4}}G_{\hat{C}_{1}...\hat{C}_{4}}G_{\hat{D}_{1}...\hat{D}_{4}}\bigg)\,,\\
\nonumber\\
[C_{(0)}]&=\nabla_{\nu}G^{\nu}+\frac{1}{3!}H_{\nu_{1}\nu_{2}\nu_{3}}G^{\nu_{1}\nu_{2}\nu_{3}}\,,\\
\nonumber\\
[C_{(1)}]^{\mu}&=\nabla_{\nu}G^{\nu\mu}+\frac{1}{3!}H_{\nu_{1}\nu_{2}\nu_{3}}G^{\nu_{1}\nu_{2}\nu_{3}\mu}\,,\\
\nonumber\\
[C_{(2)}]^{\mu_{1}\mu_{2}}&=\nabla_{\nu}G^{\nu\mu_{1}\mu_{2}}+\frac{1}{3!}H_{\nu_{1}\nu_{2}\nu_{3}}G^{(+)\nu_{1}\nu_{2}\nu_{3}\mu_{1}\mu_{2}}\,,\\
\nonumber\\
[C_{(3)}]^{\mu_{1}\mu_{2}\mu_{3}}&=\nabla_{\nu}G^{\nu\mu_{1}\mu_{2}\mu_{3}}-\frac{w}{3!4!} E^{\mu_{1}}{}_{\hat{B}_{1}}E^{\mu_{2}}{}_{\hat{B}_{2}}E^{\mu_{3}}{}_{\hat{B}_{3}}
\epsilon^{\hat{A}_{1}\hat{A}_{2}\hat{A}_{3}\hat{B}_{1}...\hat{B}_{3}\hat{C}_{1}...\hat{C}_{4}}H_{\hat{A}_{1}\hat{A}_{2}\hat{A}_{3}}G_{\hat{C}_{1}...\hat{C}_{4}}\,,\\
\nonumber\\
[C_{(4)}]^{\mu_{1}...\mu_{4}}&=\nabla_{\nu}G^{(+)\nu\mu_{1}...\mu_{4}}-\frac{w}{3!3!} E^{\mu_{1}}{}_{\hat{B}_{1}} ...E^{\mu_{4}}{}_{\hat{B}_{4}}\epsilon^{\hat{A}_{1}\hat{A}_{2}\hat{A}_{3}\hat{B}_{1}...\hat{B}_{4}\hat{C}_{1}...\hat{C}_{3}}H_{\hat{A}_{1}\hat{A}_{2}\hat{A}_{3}}G_{\hat{C}_{1}...\hat{C}_{3}}\,,
\end{align}\label{eq:EOMSRelElectric}
\end{subequations}
where
\begin{align}
    G_{\hat{A}_{1}...\hat{A}_{5}}^{(+)}&=\frac{1}{2}\Big(
     G_{\hat{A}_{1}...\hat{A}_{5}}+\frac{w}{5!}\epsilon_{\hat{A}_{1}...\hat{A}_{5}\hat{B}_{1}...\hat{B}_{5}}G^{\hat{B}_{1}...\hat{B}_{5}}\Big)
\end{align}

Full dualization of the RR equations with $n\geqslant 3$ gives identically satisfied equations (Bianchi). From the expression above, one may expect that the limit we took in the democratic theory, in this case, does not yield the same result. This can be understood, for instance, by considering the term appearing in the second line of the metric equation, \autoref{eq:RelGElectric},
\begin{align}
\sum\, G_{(2n)} \cdot G_{(2n)}.
\end{align}
An analogous term appears in the relativistic democratic action, except that there the sum runs over the full set of field strengths of the democratic formulation. From \autoref{subsec:Action} we have learned that the cancellation, in its $\cc{}$ expansion of the order $\cc{0}$, strongly relies on the presence of the higher rank field strengths. This means that we now expect this term to contribute at a higher $\cc{}$ power than its homologous term in the democratic action. Since the NSNS sector is unaffected by going electric, this suggests that we may not recover the same limit. To make this argument more precise, we can compute the limit of the Poisson combinations, \autoref{eq:PoissonCombinationNS} in the NSNS sector. We find that  
\begin{subequations}
\begin{align}
\accentset{(+2)}{[P_{+}]}=&\,\frac{1}{2\cdot 4!}{\rm e}^{2\phi}r^{a_{1}...a_{4}}\bigg(r_{a_{1}...a_{4}}+\frac{w}{4!}\epsilon_{a_{1}...a_{4}b_{1}...b_{4}}r^{b_{1}...b_{4}}\bigg)+\nonumber\\
&+\frac{1}{2\cdot 4!}{\rm e}^{2\phi}\bigg(r_{a_{1}a_{2}a_{3}}-\frac{w}{5!}\epsilon_{a_{1}a_{2}a_{3}b_{1}...b_{5}}r^{b_{1}...b_{5}}\bigg)\bigg(r^{a_{1}a_{2}a_{3}}-\frac{w}{5!}\epsilon^{a_{1}a_{2}a_{3}c_{1}...c_{5}}r_{c_{1}...c_{5}}\bigg)\,,\\
\accentset{(+2)}{[P_{-}]}=&\,t_{abA}t^{abA}+{\rm e}^{2\phi}\Big(2r_{(0)}^2+2r_{a}r^{a}+r_{ab}r^{ab}\Big)+\nonumber\\
&+\frac{1}{2\cdot 4!}{\rm e}^{2\phi}r^{a_{1}...a_{4}}\bigg(r_{a_{1}...a_{4}}-\frac{w}{4!}\epsilon_{a_{1}...a_{4}b_{1}...b_{4}}r^{b_{1}...b_{4}}\bigg)+\nonumber\\
&+\frac{3}{16}{\rm e}^{2\phi}\bigg(r_{a_{1}a_{2}a_{3}}+\frac{w}{3\cdot 5!}\epsilon_{a_{1}a_{2}a_{3}b_{1}...b_{5}}r^{b_{1}...b_{5}}\bigg)\bigg(r^{a_{1}a_{2}a_{3}}+\frac{w}{3\cdot   5!}\epsilon^{a_{1}a_{2}a_{3}c_{1}...c_{5}}r_{c_{1}...c_{5}}\bigg)\,.
\end{align}
\end{subequations}
This implies that, while $[P_{-}]$ occurs at the same order as in the democratic theory with some differences, mainly residing in the fact that the field strengths with rank higher than five now do not appear, $[P_{+}]$ occurs at a different order. 
In particular, the contribution of the NSNS sector has been completely removed by the limit, being now sub-leading, and the resulting equation does not have the form of a Poisson-like equation; rather, it poses constraints on $r_{(0|4)}$ and $r_{(0|3)}\,, r_{(0|5)} $  in type IIA and type IIB theory respectively. In type IIA it imposes that  $r_{(0|4)}$ satisfies the duality relation in the transverse space while in type IIB it imposes the duality relation between $r_{(0|3)}$ and $r_{(0|5)}$. In general, then, going electric and performing the NR limit do not commute. However, one can recover the results obtained by first taking the limit of the democratic EOMs and then going electric, \autoref{eq:NRElectrictEOMs}, by supplementing the relativistic EOMs with an extra constraint \cite{Bergshoeff:2024ipq}. In type IIA, this constraint is the extra EOM provided by the Lagrange multiplier used to cancel divergences in the action of the electric theory \cite{Blair:2021waq, Bergshoeff:2024nin}. In type IIB an analogous situation applies. The extra equation allows us to cancel the leading term in the $[P_{+}]$ combination and to obtain the Poisson equation.  The non-commutativity in type IIB is related to the starting point \autoref{eq:EOMSRelElectric} that we have chosen. If, instead of using the self-duality condition in \autoref{eq:EOMSRelElectric}, it is kept as an independent equation and combined with the EOMs before taking the limit, the Poisson equation is recovered.
We should remark that the limit of the EOMs after reducing to the electric type IIA and type IIB theories is not ill-defined; it just does not coincide with the electric reduction of the NR democratic theories.

\subsection{S-Duality and the Poisson Equation(s)}
\label{sec:sl2}
We have mentioned that the democratic formulation, that we are considering in the present work, does not preserve the SL(2,$\mathbb{R}$) symmetry of type IIB supergravity; however, the symmetry should emerge, at the level of the equations of motion, after imposing the duality conditions, i.e. after going electric. In particular, it is realized via the following transformations:
\begin{subequations}
\begin{align}
G_{\mu\nu}^{\prime}&=\Big[(\gamma\, C_{(0)}+\delta)^{2}+\gamma^{2}\, {\rm e}^{-2\Phi}\Big]^{1/2}G_{\mu\nu}\,,\\
\Phi^{\prime}&=\Phi+\ln\Big[(\gamma\, C_{(0)}+\delta)^{2}+\gamma^{2}\,{\rm e}^{-2\Phi}\Big]\,,\\
C_{(0)}^{\prime}&=\dfrac{(\alpha\, C_{(0)}+\beta)(\gamma\, C_{(0)}+\delta)+\alpha\gamma\, {\rm e}^{-2\Phi}}{(\gamma\, C_{(0)}+\delta)^{2}+\gamma^{2}\,{\rm e}^{-2\Phi}}\,,\\
B^{\prime}&=\delta\, B+\gamma\, C_{(2)}\,,\\
C_{(2)}^{\prime}&=\alpha\, C_{(2)}+\beta\, B\,,\\
C_{(4)}^{\prime}&=C_{(4)}-\frac{1}{2}B\wedge C_{(2)}+\frac{1}{2}(\alpha\, C_{(2)}+\beta\, B)\wedge (\delta\, B+\gamma\, C_{(2)})\,,
\end{align}
\end{subequations}
where $\alpha\,,\beta,\gamma,\delta$ are SL(2,$\mathbb{R}$) parameters satisfying $\alpha\delta-\gamma\beta=1$. Taking the limit of the transformation rules, we obtain: 
\begin{subequations}
\begin{align}
\tau^{\prime}_{\mu}{}^{A}&=(\gamma\, k_{(0)}+\delta)^{\frac{1}{2}}\,\tau_{\mu}{}^{A}\,,\\
e^{\prime}_{\mu}{}^{a}&=(\gamma\, k_{(0)}+\delta)^{\frac{1}{2}}\,e_{\mu}{}^{a}\,,\\
k_{(0)}^{\prime}&=\frac{\alpha\, k_{(0)}+\beta}{\gamma\, k_{(0)}+\delta}\,,\\
\phi^{\prime}&=\phi +2\ln |\gamma\, k_{(0)}+\delta|\,,\\
b^{\prime}&=\delta\, b+\gamma\, k_{(2)}-\frac{\gamma^{2}}{2(\gamma\, k_{(0)}+\delta)}l\,{\rm e}^{-2\phi}\,,\\
k_{(2)}^{\prime}&=\beta\, b+\alpha\, k_{(2)}-\frac{\gamma\,[1+\alpha\,(\gamma\, k_{(0)}+\delta)]}{2(\gamma\, k_{(0)}+\delta)^{2}}l\,{\rm e}^{-2\phi}\,,\\
k_{(4)}^{\prime}&=k_{(4)}+\frac{1}{2}\Big(\beta\delta\, b\wedge b+\alpha\gamma\, k_{(2)}\wedge k_{(2)}+2\beta\gamma\, b\wedge k_{(2)}\Big)-\frac{\gamma^{2}\, {\rm e}^{-2\phi}}{2(\gamma\, k_{(0)}+\delta)}l\wedge (\alpha\, k_{(2)}+\beta\, b)\,.
\end{align}
\end{subequations}
 The limit of the SL$(2,\mathbb{R})$ transformation rules is given in eq. (A.4) of \cite{Bergshoeff:2022iss} (see also \cite{Bergshoeff:2023ogz}) with a change of sign in $b_{\mu\nu}$ to match our conventions.
 In the relativistic case, the SL$(2,\mathbb{R})$ symmetry is lost in the democratic formulation, but it is restored at the level of the equations of motion, going electric. At the non-relativistic level, we expect something similar to happen, with an important caveat. In particular, we expect that, once the limit is taken at the level of the EOMs, the non-relativistic S-duality symmetry studied in \cite{Bergshoeff:2023ogz, Bergshoeff:2022iss} is automatically restored upon imposing all duality relations except that of the 5-form field strength. Keeping this in mind, we do not aim for a detailed study of the action of the non-relativistic SL$(2,\mathbb{R})$ on all the EOMs; rather, we would like to focus on an aspect that poses an important question. We have evidenced that there are two Poisson equations, an RR Poisson $\accentset{(-2)}{[R_{(0)+}]}$ and an NSNS $\accentset{(-2)}{[P_{+}]}$, the former coming from the NR action, the latter obtainable only by performing the limit of the EOMs. Furthermore, we know that our electric equations, with the caveat discussed above, correspond to those described by the action discussed in \cite{Bergshoeff:2023ogz}. That action is invariant under the non-relativistic SL$(2,\mathbb{R})$ symmetry, implying the set of equations is closed under the action of the symmetry. Then it is natural to ask how the NSNS Poisson equation is included in the picture. To clarify this, we can focus on the Laplacian terms acting on the two candidates for the role of Newton's potential appearing in the two Poisson equations, 
\begin{subequations}
\begin{align}
\accentset{(-2)}{[P_{+}]}&\approx \epsilon^{AB}h^{\mu\nu}\partial_{\mu}\partial_{\nu}b_{AB}+...\,,\\
\accentset{(-2)}{[R_{(0)+}]}&\approx \epsilon^{AB}h^{\mu\nu}\partial_{\mu}\partial_{\nu}(k_{AB}-k_{(0)}b_{AB})+...\,.
\end{align}
\end{subequations}
The non-relativistic SL$(2,\mathbb{R})$ acts as
\begin{subequations}
\begin{align}
b_{AB}^{\prime}&=\frac{\delta b_{AB}+\gamma k_{AB}}{\gamma k_{(0)}+\delta}+...\,\,,\\
(k_{AB}-k_{(0)}b_{AB})^{\prime}&=\frac{k_{AB}-k_{(0)}b_{AB}}{(\gamma k_{(0)}+\delta)^2}+...\,\,,
\end{align}
\end{subequations}
where dots denote terms proportional to $\phi$ and $k_{(0)}$ only. This implies that $\accentset{(-2)}{[P_{+}]}$ goes to itself plus a term proportional to $\accentset{(-2)}{[R_{(0)+}]}$ under the action of the  NR SL$(2,\mathbb{R})$, while  $\accentset{(-2)}{[R_{(0)+}]}$ cannot go back to $\accentset{(-2)}{[P_{+}]}$ under the same action. This property is strongly related to the polynomial realization of the NR SL$(2,\mathbb{R})$ and ensures that the system of equations remains consistent with and without the NSNS Poisson equation.

We have, so far, studied the NR limit of the democratic theory both at the level of the action and equations of motion. In the next section, we study some NR solutions of the theory we have obtained.

\FloatBarrier

\section{Solutions}
\label{sec:solutions}

In this section, we are going to present a set of solutions of type II theories. Although our analysis is intended to be systematic, it is not exhaustive.

Let us firstly elaborate on a criterion that, in certain cases, turns out to be useful to find new NR solutions. We consider the set of relativistic EOMs, denoted by $[X_{i}]$, indexed by $i$. The ansatze considered to perform the limit \autoref{eq:ansatze} induce a finite expansion in $\cc{}$ of the equations, of the form
\begin{align}
[X_{i}]&=\cc{n_{i}}\accentset{(n_{i})}{[X_{i}]}+\cc{n_{i}-2}\accentset{(n_{i}-2)}{[X_{i}]}+...+\cc{n_{i}-m_{i}}\accentset{(n_{i}-m_{i})}{[X_{i}]}\,,\label{eq:EOMexpansion}
\end{align}
for some integers $n_{i}$ and $m_{i}$. So far, we are still in the relativistic realm, and we have only applied a redefinition to bring our fields into the form of \autoref{eq:ansatze}.
If the set of EOMs is evaluated on a relativistic solution that can be brought to the form \autoref{eq:ansatze} via a redefinition, then not only \autoref{eq:EOMexpansion} vanishes, but every term in it vanishes separately, \emph{i.e.},
\begin{align}
[X_{i}]_{\text{sol}}=0\quad \Longleftrightarrow\quad \Big\{
\,\,\accentset{(n_{i})}{[X_{i}]}\,,\accentset{(n_{i}-2)}{[X_{i}]}\,,....\,,\accentset{(n_{i}-m_{i})}{[X_{i}]}\,\,\Big\}_{\text{sol}}=0\,,
\end{align}
where the subscript ``sol'' means evaluated on the solution. The set of non-relativistic equations corresponds just to the leading orders of the expansion of the field equation,
\begin{align}
\accentset{(n_{i})}{[X_{i}]}=0\,.
\end{align}
Thus, they are also satisfied by the relativistic solution. This leads to our first statement: if a relativistic solution \textit{fits the ansatz}, namely, can be brought into the form of \autoref{eq:ansatze} via a redefinition, then the associated NR configuration, namely the expression of the NR fields, that is read off directly from \autoref{eq:ansatze}, defines a NR solution.\\

On the other hand, this argument also suggests a way to construct NR solutions that go beyond relativistic ones. Since the NR equations only amount to the leading order of each equation appearing in \autoref{eq:EOMexpansion}, while the relativistic ones correspond to the vanishing of every single order term, one can start with a relativistic solution that fits our ansatze and then deform it in such a way to preserve the vanishing of the leading orders of the expansion of the equations of motion, while spoiling the vanishing of one or more of the sub-leading orders.
The NR solutions generated in this way are particularly interesting. Indeed, if starting from the explicit expression of the NR fields, we rebuild the relativistic solution (for example,  we write the metric $g_{\mu\nu}=\cc{2}\tau_{\mu\nu}+h_{\mu\nu}$ starting from the longitudinal and transverse vielbein), this does not lead to a relativistic solution. An explicit realization of this mechanism will be presented in \autoref{subsec:dpbranesSol}.

We now turn to explicit NR solutions. Based on their coordinate dependence, we classify them into two categories:

\begin{enumerate}
\item[(i)] configurations admitting a spacelike longitudinal isometry, which are related to relativistic solutions with a null isometry direction via a NR T-duality, and
\item[(ii)] configurations without a longitudinal spatial isometry and are genuinely NR, in the sense that they cannot be mapped to relativistic solutions via a T-duality.
\end{enumerate}

The isometry is not to be considered as a spacetime isometry, but rather as a sigma model isometry. Since the NR fields are only defined up to the local
symmetries of \autoref{subsec:Symmetries}, a vector $\xi^{\mu}$ defines an isometry direction if its Lie derivative can be compensated by a combination
of them,
\begin{subequations}
    \begin{align}
  \mathcal{L}_\xi \tau_\mu{}^A &= \lambda^{A}{}_{B}\tau_{\mu}{}^{B} + \lambda_D\,\tau_\mu{}^A\,, \\[1ex]
  \mathcal{L}_\xi e_\mu{}^a &=\lambda^{a}{}_{b}e_{\mu}{}^{b}+\lambda^{a}{}_{A}\tau_{\mu}{}^{A}\,,\\[1ex]
  \mathcal{L}_\xi b_{\mu\nu} &= 2 \lambda^{A}{}_{a}\tau_{[\mu}{}^{B}e_{\nu]}{}^{a}\epsilon_{AB}+ 2\,\partial_{[\mu}\theta_{\nu]}\,, \\[1ex]
  \mathcal{L}_\xi \phi &= \lambda_D\,,
\end{align}
\end{subequations}
where $\mathcal{L}_{\xi}$ denotes Lie derivative,  $\lambda_D$ is the dilatation parameter, $\theta_\mu$ is an arbitrary one-form, $\lambda^{A}{}_{B}$ denotes longitudinal Lorentz transformations,
$\lambda^{a}{}_{b}$ are transverse rotations and $\lambda^{A}{}_{a}=- \lambda^{a}{}_{A}$ are string Galilean boosts. Analogous relations hold for the RR fields.

For the first class of solutions, the Buscher rules that map relativistic to NR solutions \cite{Bergshoeff:2018yvt, Bergshoeff_2019, Gomis:2020izd, Ebert:2021mfu}, and vice versa, are collected in \autoref{sec:Buscher}.

For all the solutions of this section, except in \autoref{sec:f1d0d8}, the longitudinal and transverse vielbein will have a block-diagonal form with square blocks. This means that $\tau_{\mu}{}^{A}$ is only non-zero if the index $\mu$ corresponds to the coordinates $t$ or $y$ while $e_{\mu}{}^{a}$ is non-zero only when $\mu$ takes value corresponding to the $x_{(k)}$ coordinates, or, equivalently $e_{t}{}^{a}=e_{y}{}^{a}=0$. For this reason, we can refer to $\{t,y\}$ and $x_{(k)}$ as longitudinal and transverse coordinates with respect to the foliation, respectively.
For any configuration, only the non-vanishing components are listed; all the fields not appearing should be understood as trivial.

\subsection{NSNS Solutions}
\label{subsec:NSNSSol}

\subsubsection*{NR T-Dual Solutions}

Before studying some examples of solutions of NR type II theories, we review here the NSNS configurations that have been obtained from relativistic solutions by performing an NR T-duality along a null isometry direction \cite{Bergshoeff:2022pzk, Danielsson:2000mu}.

The first is the so-called unwound string, a solution consisting of a 1-brane type metric with $b=0$ and depending only on the transverse coordinates $x_{(8)}$. It maps, via NR T-duality along a longitudinal isometry direction, to a F1-string  of the relativistic theory.   
\begin{subequations}
\begin{align}
ds_{\tau}^2 =&\ -H^{-2}\, dt^2 + (dy + (H^{-1}-1)dt)^2
\ ,
&
\phi =&\ \phi_0 - \frac{1}{2}\ln H \ ,
\\
ds_{e}^2 =&\ dx_{(8)}^2 \,,
&
\Delta_{x} H=&\ 0\,,
\end{align}
\end{subequations}
where $H=H(x_{(8)})$ and $\Delta_x$ denotes the Laplace operator with respect to the full set of spatial coordinates $x_{(8)}=(x^1,\ldots,x^8)$.

On the other hand, the so-called winding string is a solution with flat metric and nontrivial Kalb-Ramond 2-form depending on the transverse coordinates $x_{(8)}$. It can be obtained from the  $pp$-wave via a T-duality along a null isometry direction.
\begin{subequations}
\begin{align}
ds_{\tau}^2 =&\ - dt^2 + dy^2 \ , 
&
\phi =&\ \phi_0 \ , 
\\
ds_{e}^2=&\ dx_{(8)}^2 \ ,
&
b_{ty} =&\ 1+\frac{Q_H}{|x_{(8)}|^{6}}
\ .
\end{align}
\end{subequations}

Finally, we review the NR NS5-brane solution, which maps to the relativistic NS5-brane solution via an NR T-duality along the longitudinal spacelike isometry direction corresponding to the $y$ coordinate \cite{Bergshoeff:2022pzk, Harmark:2025ikv}. This solution extends along the directions $\{t,y,z_{(4)}\}$ and is parametrized by $H(x_{(4)})$, which depends on the coordinates $x^m$, $m=1,\ldots,4$:
\begin{subequations}
\begin{align}
ds_{\tau}^2 =&\ - dt^2 + dy^2 \ , 
&
\phi =&\ \phi_0 + \frac{1}{2}\ln H
\ ,
\\
ds_{e}^2=&\ dz_{(4)}^2 + H\,dx_{(4)}^2
\ ,
&
h_{mnp}=&\ \epsilon_{mnp}{}^{q}\,\partial_{q}H \ ,
\\
H =&\ 1+\frac{Q}{|x_{(4)}|^2}
\ ,
&
m,n,p,\ldots =&\ 1,\ldots, 4\,.
\end{align}
\end{subequations}
In the next subsection we try to generalize the solutions just reviewed, not only by considering configurations involving RR fields, but also by studying pure NSNS configurations not straightforwardly T-dualizable to relativistic solutions.

\subsubsection*{NR Dilatonic String}
This solution amounts to a vanishing 2-form $b$ and a nontrivial 1-brane metric. It is parametrized by the dilaton constant coupling $\xi$ and the function $H=H(y)$. The field setup is:
\begin{subequations}
\begin{align}
ds_{\tau}^2 =&\ 
- H^{-1}dt^2 + dy^2 \ , 
&
\phi =&\ \phi_0-  \frac{\xi}{2}\ln H \ , 
\\
ds_{e}^2=&\ H^{-1} dz^2 + dx_{(7)}^2 \ ,
&
0=&\
(-5 + 3\xi) H'(y)^2 + (3 - 2 \xi) H(y) H''(y) 
\ .
\end{align}
\end{subequations}
Solving the ODE we have
\begin{align}
H(y)= 
\left\{ 
\begin{array}{l c l}
H_0| y+ \alpha|^{\frac{3-2\xi}{\xi-2}} \ , \ 
&\text{for}&  \xi\neq 2 \ ,
\\
H_0 \exp ( \alpha y)\,,
&\text{for}& \xi =2
\ ,
\end{array}
\right.
\end{align}
where $H_0$ and $\alpha$ are two integration constants. For generic values of the coupling, this configuration admits no longitudinal spacelike isometry. It therefore cannot be mapped to a relativistic solution by an NR T-duality, and it is genuinely non-relativistic.

\subsubsection*{NR Skew NS 5-Brane}
Different from the T-dualized NR 5-brane shown above, this solution is parametrized by a function $H(y)$. The dilaton dependence is parametrized by the coefficient $\xi$, which reduces to the standard coupling when $\xi=1$:
\begin{subequations}
\begin{align}
ds_{\tau}^2 =&\ - dt^2 + H dy^2 \ ,
&
\phi = \phi_0 + \frac{\xi}{2}\ln H
\ ,
\\
ds_{e}^2 =&\ dz_{(5)}^2 + H\,dx_{(3)}^2
\ ,
&
-3 (-1 + \xi)H'(y)^2 + (-3 + 2\xi) H(y) H''(y)=&\ 0
\ .
\end{align}
\end{subequations}
Depending on $\xi$, the solution to the ODE is
\begin{align}
H(y)= 
\left\{ 
\begin{array}{l c l}
H_0| y \xi + \alpha|^{\frac{3-2\xi}{\xi}}
&\text{for}&  \xi\neq 0 \,,
\\
H_0 \exp ( \alpha y)
&\text{for}& \xi=0
\ .
\end{array}
\right.
\end{align}

The case $\xi=1$ amounts to a codimension-1 harmonicity condition $H''(y)=0$. In general, this solution admits no longitudinal spacelike isometry and hence no NR T-dual relativistic counterpart. We call this solution the NR Skew NS 5-Brane because it depends on the longitudinal coordinate $y$ in the directions transverse to and longitudinal with respect to the foliation.

\subsection{NR D$p$ Branes}
\label{subsec:dpbranesSol}
In this subsection, we construct solutions with nontrivial Ramond-Ramond potentials $k_{(p+1)}$ with $p\le6$ and vanishing Romans mass, $r_{(0)}$.\footnote{Despite considering objects with codimension $\ge3$, analogous results hold for NR D$7$ branes.} Our starting point is the relativistic F1-D$p$-brane solution, with the D$p$-brane spanning the coordinates $\{t,z_{(p)}\}$ and the F1 string oriented along the $y$-direction:\footnote{Note that $y$ is still a longitudinal coordinate with respect to the flat space decomposition, as discussed at the beginning of \autoref{sec:solutions}.}
\footnote{Let us note that $C_{(4)}$ does not yield a self-dual $G_{(5)}$ field strength, which has to be completed by hand to satisfy \autoref{eq:Hodgeduality}.}
\begin{subequations}
\begin{align}
 ds^2 =&\ 
 - H_{\text{F1}}^{-1} H_{\text{D$p$}}^{-1/2} dt^2
 + H_{\text{F1}}^{-1} H_{\text{D$p$}}^{1/2} dy^2
 + H_{\text{D$p$}}^{-1/2} dz_{(p)}^2
 + H_{\text{D$p$}}^{1/2} dx_{(8-p)}^2\,,\\
\Phi =&\ \phi_0 -\frac12\ln H_{\rm F1}- \frac{p-3}{4}\ln{H_{\text{D$p$}} }\,,\\
B_{ty} =&\ H_{\text{F1}}^{-1} -1 \,,\\
C_{tz_1\ldots z_p} =&\ e^{-\phi_0}(H_{\text{D$p$}}^{-1} -1) \,,
\end{align}\label{eq:F1Dp}
\end{subequations}
where  $H_{\text{F1}}(x_i)$ and $H_{\text{D$p$}}(y,x_i)$, with $i=1,\ldots, 8-p$, satisfy
\begin{align}
\Delta_x H_{\text{F1}} =&\ 0 \ ,
&
\left(H_{\text{F1}} \Delta_y  + \Delta_x \right) H_{\text{D$p$}} =&\ 0 \ .\label{eq:EOMreduced}
\end{align}
We now smear the F1 over the whole space. As a consequence, the harmonic function $H_{\text{F1}}$ becomes constant, with the corresponding F1 charge rescaled by an appropriate power of $\cc{}$. In particular, we choose
\begin{align}
H_{\text{F1}}= \cc{-2}\,.
\end{align}
 and obtain the following configuration
\begin{subequations}
\begin{align}
ds^2 =&\ H_{\text{D$p$}}^{-1/2} (-\cc{2} dt^2 + dz_{(p)}^2) + H_{\text{D$p$}}^{1/2} (\cc{2} dy^2 + dx_{(8-p)}^2) \,,\\
\Phi =&\ \phi_0 + \ln \cc{} - \frac{p-3}{4}\ln{H_{\text{D$p$}} }\,, \\
B_{ty}=&\ \cc{2}-1 \,,\\
C_{tz_1\cdots z_p} =&e^{-\phi_0}(H_{\text{D$p$}}^{-1}-1)\,.
\end{align}
\end{subequations}
When taking $\cc{}\to\infty$,  \autoref{eq:EOMreduced} reduces to:
\begin{align}
\left(\cc{-2}  \Delta_y  + \Delta_x \right)     H_{\text{D$p$}}=0\qquad \longrightarrow \qquad \Delta_x  H_{\text{D$p$}}=0\,.
\label{eq:LimitReducedEOM}
\end{align}
The constant $-1$ in $B_{ty}$ is pure gauge, and we can therefore set $B_{ty}=\cc{2}$. Being a type II solution and fitting in our NR ansatz, the following identification of the fields
\begin{subequations}
\begin{align}
ds^2_\tau =&\ -H_{\text{D$p$}}^{-1/2} dt^2 +  H_{\text{D$p$}}^{1/2} dy^2 \ ,
&
\phi =&\ \phi_0 -\frac{p-3}{4}\ln H_{\text{D$p$}} \ ,
\\
ds^2_e =&\  H_{\text{D$p$}}^{-1/2}  dz_{(p)}^2 + H_{\text{D$p$}}^{1/2}  dx_{(8-p)}^2 \ ,
& k_{tz_1\cdots z_p} =&\ e^{-\phi_0}(H_{\text{D$p$}}^{-1}-1)\,,\\ 
 \Delta_x H_{\text{D$p$}}=&\ 0\,, 
\end{align}
\label{sol:NR dp brane}
\end{subequations}
defines a consistent solution of our NR equations. Let us note that for D3- and D4-branes, the field strengths obtained from this configuration do not satisfy the self-duality conditions \autoref{eq:dualityrel}. Instead, they have to be combined with their dual ones to obtain the correct self-dual combination.

If the NR D$p$-brane is smeared along $y$, the direction $\partial_y$ becomes a longitudinal spacelike isometry. This means it can be mapped, via T-duality, to a relativistic D$(p+1)$-brane with a null isometry direction \cite{Gomis:2020izd, Ebert:2021mfu}.  We will refer to this case as the NR T-dual D$p$-brane. An analogous solution was obtained in \cite{Harmark:2025ikv}.

On the other hand, if we drop the dependence on $x_i$ from $H_{\text{D}p}$, the equations of motion no longer constrain the harmonic function. This case is equivalent to the M2-brane solution of NR eleven-dimensional supergravity found in~\cite{Bergshoeff:2024nin}. In particular,  smearing and compactifying the M2-brane along one of the two spacelike longitudinal directions of the membrane foliation yields the NR D2-brane solution discussed here. The solution found in \cite{Blair:2024aqz}, see eq. (3.33), is a particular case of this family of solutions, corresponding to a specific choice of $H_{\text{D}p}(y)$.  The solutions with arbitrary $H_{\text{D}p}(y)$ can be further generalized to the NR dilatonic D$p$-brane presented below.

\subsubsection*{NR Dilatonic D$p$-brane}
\label{sec:unconstrained-dp}
We now present a new class of NR D$p$-brane solutions, parametrized by a function $H(y)$: 
\begin{subequations}
\begin{align}
    ds_\tau^2 =&\ - H^{-1/2}dt^2 + H^{1/2} dy^2 \ ,
    &
    \phi =&\ \phi_0 -\xi \frac{p-3}{4}\ln{H } ,
    \\
    ds_e^2 =&\  H^{-1/2} dz_{(p)}^2 + H^{1/2} dx_{(8-p)}^2\ ,
    &
    k_{tz_1\cdots z_p} =&\  \lambda (H^{-\gamma}-1) \ ,
\end{align}\label{eq:DilatonicNRDpbrane}
\end{subequations}
where $\xi$ is a constant coupling, $\lambda$ a normalization constant, and $H(y)$ satisfies
\begin{align}
    2 (\xi-1)(3-p) H H''+(H')^2 \left(7-3p + 3\xi(p-3) + 2 e^{2 \phi_0}\,\lambda^2\, \gamma ^2 \,   H^{\frac{p(1-\xi)+3\xi + 1 -4\gamma}{2}}\right)= 0\,.
\label{eq: dilatonic dp-brane}
\end{align}
For $\xi=1, \gamma=1$ and
$\lambda=\pm e^{-\phi_0}$, this solution reproduces the
$x$-independent case of \autoref{sol:NR dp brane}.
Let us note that this solution has nonzero longitudinal torsion $t_{AB}{}^{C}$. This solution is genuinely NR, as for generic values of the parameters $\xi, \gamma$, and $\lambda$, the configuration admits no longitudinal spacelike isometries.
 
It is also worth emphasizing that the dilatonic NR D$p$-brane  fails to satisfy the sub-leading NR equations whenever $ \Delta_y H(y)\neq 0 $. This provides an explicit realization of the solution-generating procedure introduced at the beginning of this section: the resulting configuration solves the NR equations of motion, \autoref{eq:NRElectrictEOMs}, but does not correspond to a relativistic solution.

\subsection{NR F1--D$p$ Intersections}
\label{subsec:F1-Dp} 

The construction of intersecting brane solutions based on fully smeared branes has been explored in the context of D1- and D3-brane foliations \cite{Lambert:2024yjk,Lambert:2024ncn}.\footnote{While the former may be related to the F1 foliation employed in this work through an SL(2,$\mathbb{R}$) transformation, the latter
requires a different ansatz. In particular, a D3-brane ansatz is the natural choice from the point of view of the divergence cancellation discussed in
\cite{Bergshoeff:2024ipq}.}

In this subsection, we obtain genuine NR F1--D$p$ intersections as follows: we start from an NR ansatz and determine the conditions under which
it solves the NR EOMs, \autoref{eq:NRElectrictEOMs}.  Although we focus on the F1--D$p$ case, a similar procedure can be carried out for NR D$p$--D$q$ configurations.  In particular, we consider the two configurations shown in \autoref{tab:F1-Dp transverse} and \autoref{tab:F1-Dp embedded}, with the F1 transverse to the D$p$-brane and embedded within it. Both are parametrized by the functions $H_{\text{F1}}(y)$, $H_{\text{D$p$}}(y)$ and $G(y,x_i)$.

\begin{table}[t]
\centering
\renewcommand{\arraystretch}{1.2}
\begin{tabular}{lccccc}
\hline
 & $t$ & $y$ & $\ell$ & $z_{(p)}$ & $x_{(7-p)}$ \\\hline\hline
 F1 & $\times$ & & $\times$ & & \\
 D$p$ & $\times$ & & & $\times$ & \\
\hline 
\end{tabular}
\vspace{8pt}
\caption{F1 transverse to the D$p$-brane.}
\label{tab:F1-Dp transverse}
\end{table}

For the F1 transverse to the D$p$-brane, \autoref{tab:F1-Dp transverse}, we seek a solution of the form
\begin{subequations}
\begin{align}
    ds_\tau^2 =&\ - H_{\text{F1}}^{-1}H_{\text{D$p$}}^{-1/2}dt^2 + H_{\text{D$p$}}^{1/2} dy^2 \ ,
\\
    ds_e^2 =&\  H_{\text{F1}}^{-1}H_{\text{D$p$}}^{1/2} d\ell^2 + H_{\text{D$p$}}^{-1/2} dz_{(p)}^2 + H_{\text{D$p$}}^{1/2} dx_{(7-p)}^2 \ ,
\\
 \phi =&\ \phi_0 - \frac{p-3}{4}\ln{H_{\text{D$p$}}} -\frac{1}{2} \ln{H_{\text{F1}}} ,
    \\
    k_{tz_1\cdots z_p} =&\  \lambda (H_{\text{D$p$}}^{-\gamma}-1) \ ,
    \\
    b_{t\ell} =&\   G(y,  x_i) \,.
\end{align}
\end{subequations}
The NR EOMs, \autoref{eq:NRElectrictEOMs}, are satisfied provided the aforementioned functions obey the following equations:
\begin{subequations}
\begin{align}
\begin{split}
\bigg(-1 + e^{2\phi_0}\lambda^2 \gamma^2\, H_{\text{D$p$}}(y)^{2-2\gamma}\bigg)H_{\text{D$p$}}'(y)^2 H_{\text{F1}}(y)^2 +&  \\  +H_{\text{D$p$}}(y)^2\bigg(-2H_{\text{F1}}'(y)^2 + H_{\text{F1}}(y)H_{\text{F1}}''(y) + H_{\text{F1}}(y)^4 \left(\nabla_{x} G(y, x_i)\right)^2\bigg)  &=\ 0 \,,
\end{split} \\
\Delta_{x} G(y, x_i) &=\ 0 \,.
\end{align}
\end{subequations}
The specific dependence on the coordinates $x_{i}$ imposes the consistency condition
\begin{align}
   \left(\nabla_{x} G(y,x_{i})\right)^2= g(y) \, 
   \label{eq: consistency condition}
\end{align}
where $g(y)$ is an arbitrary function. For instance, one solution for $G(y, x_{i})$ is
\begin{align}
G(y, x_{i}) = v_i(y) x^i+ w(y)
\ , \qquad g(y) = v_i(y) v_i(y) \ge 0  \ .
\end{align}

For the F1 embedded within the D$p$-brane, \autoref{tab:F1-Dp embedded}, we consider instead
\begin{table}[t]
\centering
\renewcommand{\arraystretch}{1.2}
\begin{tabular}{lccccc}
\hline
 & $t$ & $y$ & $\ell$ & $z_{(p-1)}$ & $x_{(8-p)}$ \\\hline\hline
 F1 & $\times$ & & $\times$ & & \\
 D$p$ & $\times$ & & $\times$ & $\times$ & \\
\hline 
\end{tabular}
\vspace{8pt}
\caption{F1 embedded within the D$p$-brane.}
\label{tab:F1-Dp embedded}
\end{table}
\begin{subequations}
\begin{align}
    ds_\tau^2 =&\ - H_{\text{F1}}^{-1}H_{\text{D$p$}}^{-1/2}dt^2 + H_{\text{D$p$}}^{1/2} dy^2 \ ,
\\
    ds_e^2 =&\  H_{\text{F1}}^{-1}H_{\text{D$p$}}^{-1/2} d\ell^2 + H_{\text{D$p$}}^{-1/2} dz_{(p-1)}^2 + H_{\text{D$p$}}^{1/2} dx_{(8-p)}^2 \ ,
\\
 \phi =&\ \phi_0 - \frac{p-3}{4}\ln{H_{\text{D$p$}}} -\frac{1}{2} \ln{H_{\text{F1}}} ,
    \\
    k_{t\ell z_1\cdots z_{p-1}} =&\ \lambda (H_{\text{D$p$}}^{-\gamma}-1) \ ,
    \\
    b_{t\ell} =&\   G(y, x_i) \,.
\end{align}
\end{subequations}
Substituting this ansatz into the NR EOMs, we obtain the following conditions:
\begin{subequations}
\begin{align} 
\bigg(-1+  e^{2\phi_0} \lambda^2 \gamma^2 \, H_{\text{F1}}(y) \, H_{\text{Dp}}^{2-2\gamma}(y) \bigg)\,H_{\text{Dp}}'(y)^2 H_{\text{F1}}(y)^2 -  H_{\text{Dp}}(y)H_{\text{F1}}(y)H_{\text{Dp}}'(y)H_{\text{F1}}'(y) +  &  \nonumber \\+ H_{\text{Dp}}(y)^2\bigg(- 2 H_{\text{F1}}'(y)^2 +   H_{\text{F1}}(y) H_{\text{F1}}''(y)+ H_{\text{Dp}}(y) H_{\text{F1}}(y)^4(\nabla_{x} G(y,x_i))^2 \bigg) &= 0\,,\\
\Delta_{x}  G(y, x_i)&=0\,.
\end{align}
\end{subequations}

The dependence on $x_i$ implies the consistency condition from \autoref{eq: consistency condition}. 
For generic profiles, the NR F1-D$p$ intersections presented in this section cannot be T-dualized to relativistic configurations.

\subsection{NR F1--D0--D8}
\label{sec:f1d0d8}

In this section we present a solution with a non‑vanishing Romans mass $r_{(0)}$. To gain some insight into the constraints imposed by the presence of $r_{(0)}$, we first consider the leading-order NR scalar equation $\accentset{(+2)}{[P_{-}]}=0$. In the electric formulation, this equation translates to the condition:
\begin{align}
 t_{abA}t^{abA} = -{\rm e}^{2\phi}\bigg(2r_{(0)}^2 + r_{a_1a_2}r^{a_1a_2}+\frac{1}{4!}\, r_{a_{1}...a_{4}} r^{a_{1}...a_{4}}\bigg) \,.
 \label{eq:F1D0D8EOM}
\end{align}
For a real RR sector, each contribution in parentheses is non-negative. Since $\eta_{00}=-1$, the equation requires a non-vanishing transverse torsion along the temporal direction, $t_{ab}{}^0\neq0$. The Romans mass therefore cannot be supported by a torsion-free geometry. 

Let us introduce coordinates $\{t,y,\ell,z,x^1,\ldots,x^6\}$.
Non-vanishing transverse torsion $t_{ab}{}^0$ can be realized by adopting the following ansatz for the temporal vielbein:
\begin{align}
    \tau^0= dt + \ell \, dz \, , \qquad t^0=d\tau^0=d\ell\wedge dz\, .
\end{align}
Then, using the function
\begin{align}
    H(\ell,y)=\ell -G(y)\, ,
\end{align}
where $G(y)$ is an arbitrary smooth function, 
and defining
\begin{align}
    P=&\ 3+\sqrt{\frac2H}G'(y)\, ,
    &
    Q=&\ \sqrt{\tfrac32+3P-P^2}\, ,
\end{align}
we find, for $H>0$, $Q^2>0$, the following solution:
\begin{subequations}
\begin{align}
\tau^0 =&\ dt+\ell \, dz \,,
&
\tau^1 =&\ H^{3/2}\, dy \, ,
\\
e^\ell =&\ H^{3/4}\, \left(d\ell+3\sqrt{\frac H2} dy+\frac Q H\tau^0\right)\, ,
&
e^z =&\ H^{3/4}\, \left(dz-\frac{P}{H} \tau^0\right)\, ,
\\
e^i =&\ H^{-3/4}\, dx^i \, ,
&
e^\phi=&\ \frac{1}{r_{(0)} H^{3/2}} \, ,
\end{align}
\end{subequations}
where $i=1,\ldots,6$ and $r_{(0)}>0$. Together with these non-vanishing electric potentials
\begin{subequations}
    \begin{align}
        b_{(2)}=&\ H^2Q dy\wedge d\ell\, ,
        \\
        k_{(1)}=&\ -r_{(0)} \sqrt2 H^{3/2}\left( \tau^0-\tfrac25 H\, dz\right)\, ,
    \end{align}
\end{subequations}
this configuration solves the full set of equations of motion. In particular, the latter impose no differential constraint on $G(y)$, thereby allowing for solutions without a longitudinal spatial isometry. 

Let us comment some properties of this solution. Firstly, since $H$ and $Q$ only depend on $\ell$ and $y$, we have $db_{(2)}=0$ and $b_{(2)}\wedge b_{(2)}=0$. Consequently, $h_{(3)}=r_{(4)}=r_{(6)}=0$, whereas the RR two-form is given by
\begin{align}
    r_{(2)}
    &=dk_{(1)}+r_{(0)}b_{(2)}
    \nonumber\\
    &=r_{(0)}\left(
    3\sqrt{\frac H2}\tau^0\wedge dH
    +H^2Q\,d y\wedge d H
    -\sqrt{2}H^{3/2}G'(y)\,d y\wedge d z
    \right)\,.
\end{align}
The only independent non-vanishing component of the transverse torsion in flat indices is $t_{\underline{\ell}\underline{z}}{}^0=H^{-3/2}$. Therefore, since $r_{ab}=0$, the scalar equation of motion \autoref{eq:F1D0D8EOM} is satisfied. 

On the other hand, this solution features a non-vanishing transverse torsion and a vanishing Kalb-Ramond field strength. The latter might suggest the absence of electric NSNS flux. However, different from the relativistic theory, $h_{(3)}$ transforms under Galilean boosts. In particular, its transverse components mix with transverse torsion:
\begin{align}
    \delta t_{ab}{}^A=0 \, \qquad\quad \delta h_{abc}= 3\epsilon^{AB} \lambda_{A[a}t_{bc]B}\, .
\end{align}
Consequently, whenever the transverse torsion is non-vanishing, as is the case here, the condition $h_{abc}=0$ is frame dependent.

To shed some light on the electric flux associated with the Kalb-Ramond field, let us examine its equations of motion. As shown in \autoref{sec:electric displacement}, the NSNS contributions of the equations $\accentset{(0)}{[B]}_{ab}$, $\accentset{(+1)}{[V_-]}_{Aa}$ and $\accentset{(+2)}{[P_-]}$ can be combined into the divergence of the following boost-invariant antisymmetric tensor density, 
\begin{dmath}
\mathcal X^{\rho\mu\nu} =\mathbf e\,e^{-2\phi}\left(
e_a{}^\rho e_b{}^\mu e_c{}^\nu h^{abc}
-3\epsilon^{AB}
\tau_A{}^{[\rho}e_a{}^\mu e_b{}^{\nu]}
t^{ab}{}_B
\right).
\label{eq:X3form}
\end{dmath}
Furthermore, the NSNS contribution of $\accentset{(0)}{[B]}^{\mu\nu}$ matches $\partial_\rho{\cal X}^{\rho\mu\nu}$:
\begin{dmath}
   \left.\accentset{(0)}{[B]}^{\mu\nu}\right|_{\rm NSNS}
   =\mathbf e^{-1}{\rm e}^{2\phi}
   \partial_\rho\mathcal X^{\rho\mu\nu}
   =
   -\frac{1}{2}\epsilon^{AB}
   \tau^\mu{}_A\tau^\nu{}_B
   \left.\accentset{(+2)}{[P_-]}\right|_{\rm NSNS}
   -2\epsilon^{AB}\tau^{[\mu}{}_A e^{\nu]}{}_a
   \left.\accentset{(+1)}{[V_-]}_{Ba}\right|_{\rm NSNS}
   +e^\mu{}_a e^\nu{}_b
   \left.\accentset{(0)}{[B]}_{ab}\right|_{\rm NSNS}
   \,.
\end{dmath}
The fact that $\partial_\rho\mathcal X^{\rho\mu\nu}$ arises from this variation provides a natural interpretation of $\mathcal X^{\rho\mu\nu}$ in terms of the electric flux associated with the Kalb-Ramond field. Indeed, let us remember that the NR fundamental string electrically couples to $b_{(2)}$ through the Wess-Zumino term \cite{Bergshoeff:2018yvt,Bidussi:2021ujm}. In view of \autoref{eq:X3form}, transverse torsion may therefore contribute to this flux even when $h_{(3)}=0$.

It is then natural to seek the NR analog of the relativistic 7-form $e^{-2\Phi}\star H_{(3)}$, whose integral over a 7D manifold measures the electric flux associated with F1.\footnote{The identification of this flux with a conserved and quantized F1 charge would require a separate global analysis \cite{Marolf:2000cb}.}
To this end, we will rewrite the Kalb-Ramond equation of motion in the form of a Gauss law.

Using the 10D Levi-Civita symbol
\begin{align}
\epsilon_{\mu_1\ldots\mu_{10}}=\binom{10}{2}\,  \mathbf{e}^{-1}\tau_{[\mu_{1}}{}^{A}\tau_{\mu_{2}}{}^{B}e_{\mu_{3}}{}^{a_1}\ldots e_{\mu_{10}]}{}^{a_8}\epsilon_{ABa_{1}\ldots a_{8}}  \, ,
\label{eq:levicivitaNR}
\end{align}
we define the boost-invariant 7-form
\begin{align}
    \mathcal D_{\mu_1\ldots\mu_7}
    \equiv\frac{1}{3!}
    \epsilon_{\rho\sigma\lambda\mu_1\ldots\mu_7}
    \mathcal X^{\rho\sigma\lambda}\,.
    \label{eq:D7}
\end{align}
Upon imposing the RR equations of motion and the duality relations \autoref{eq:dualityrel}, the Kalb-Ramond equation of motion can be recast in the form of a Gauss law (see \autoref{sec:electric displacement}),
\begin{align}
    d\mathcal D_{(7)}
    &=J^{\rm RR}_{(8)}\,,
    &
    J^{\rm RR}_{(8)}
    &=
    w\left(
    r_{(0)}r_{(8)}
    -r_{(2)}\wedge r_{(6)}
    +\frac12 r_{(4)}\wedge r_{(4)}
    \right)\,.
\end{align}
Thus, the structure of this equation suggests that
$\mathcal D_{(7)}$ plays the role of the magnetic dual of $h_{(3)}$ in the NR type II theory.

Evaluating $\mathcal D_{(7)}$ on our solution, we find that, despite the vanishing of $h_{(3)}$,
\begin{align}
    {\cal D}_{(7)}=-\frac{r_{(0)}^2}{H^3} \tau^0\wedge dx^1\wedge \cdots \wedge dx^6\, .
\end{align}
Namely, the solution supports a non-trivial boost invariant electric NSNS flux which, in this frame arises solely from the transverse torsion.

Using the explicit expression of the RR current, the Gauss law for this configuration results in
\begin{align}
    d{\cal D}_{(7)}= w r_{(0)} r_{(8)}\, .
\end{align}
Therefore, this relation exhibits the coupling between the Romans mass, the D0 electric sector and the NSNS electric flux characteristic of the relativistic F1–D0–D8 system \cite{Janssen:1999sa,Imamura:2001cr,Bergshoeff:2003sy}. We are thus led to interpret our solution as a torsional NR analog of the F1-D0-D8 configuration underlying the Hanany--Witten effect \cite{Hanany:1996ie}.

\section{Conclusions \& Prospects}
\label{sec:Conclusions}
In this paper, we provide a democratic formulation of the bosonic sector of NR type II supergravities, obtained as an NR limit of the bosonic sector of the relativistic democratic type II supergravities. The democratic enlargement of the RR sector is not aesthetic but operationally functional: it allows a cancellation of the divergent contributions from the RR kinetic terms in a nontrivial way, without the need for auxiliary fields, due to the absence of Chern-Simons terms, at the level of the pseudoaction. This is precisely the point where the democratic formulation proves adapted by default to the NR limit: the cancellation of the leading RR divergence is intimately tied to having the full tower of RR forms available in the theory.

To achieve this, we have used an NR redefinition ansatz for the vielbein, dilaton, Kalb–Ramond and the entire family of RR potentials and carried out the limit systematically at the level of the action, symmetries, and EOMs. The resulting NR action contains a finite NSNS sector whose finiteness relies on the well-known cancellation of divergences between the Ricci scalar and the kinetic term of the Kalb-Ramond 2-form, together with a finite RR sector whose diverging part cancels in a non-trivial way, due to a telescopic interplay of the different rank form field strengths. We have derived the NR gauge symmetries and local symmetries, including an emergent local dilatation symmetry. At the dynamical level, the NR EOMs have been derived. We have shown how the relativistic electric-magnetic duality constraints descend to the NR theory.

Finally, we have explored the solutions to illustrate both the power and the novelty of NR type II theories. After a review of the backgrounds that can be generated by NR longitudinal spatial T-duality from relativistic solutions, we have constructed families of genuinely NR solutions that cannot be mapped to relativistic configurations by T-duality, such as dilatonic strings and NS5-like solutions, as well as NR D$p$-brane geometries. 
We have obtained a solution of NR massive IIA in which the Romans mass requires non-vanishing transverse torsion. The corresponding Gauss law (see also \autoref{sec:electric displacement}) exhibits the coupling between the Romans mass, the D0 electric sector and the NSNS electric flux characteristic of the relativistic F1-D0-D8 system. We could interpret our solution as a torsional NR analog of the latter.

Regarding future work, the most natural completion of this framework is a supersymmetric formulation of the NR democratic type II theories, including consistent scalings for the fermions and SUSY parameters. Supersymmetry should then serve as an organizing principle for the solution space of \autoref{sec:solutions}, refining which families are genuinely BPS and turning some of the apparent functional freedom (\emph{e.g.}, longitudinal profiles in the genuinely NR branes) into BPS constraints. In particular, it would be important to test whether the $t_{ab}{}^A/r_{(0)}$ coexistence exhibited in the NR F1-D0-D8 configuration admits preserved supercharges and, if so, what fraction and under which geometric/flux conditions. Finally, constructing $\kappa$-symmetric NR brane actions matched to the bulk SUSY conditions would provide the most complete interpretation of the backgrounds as NR fundamental/NS/D$p$‑brane solutions and would sharpen the role of the NR duality constraints derived in \autoref{subsec:hodge-duality}.

\paragraph*{AI Disclosure.} We used ChatGPT (OpenAI) and Claude (Anthropic) as an adversarial referee, for language polishing, cross-checking some calculations and finding an F1-D0-D8 solution that cannot be T-dualized to a relativistic one, although the underlying concept was originally proposed by us.

\section*{Acknowledgments}\addcontentsline{toc}{section}{\protect\numberline{}Acknowledgments}

This work was supported by the Spanish Ministry of Science and Innovation (MCI), the State Research Agency (AEI), and the European Regional Development Fund (FEDER, EU) under grants PID2021-125700NAC22 and PID2024-155685NB-C22, and by Fundaci\'on S\'eneca of the Region of Murcia (FSRM/10.13039/100007801) under grant 22581/PI/24. The work of L.R. has been also supported by the Ramon y Cajal fellowship RYC2023-042671-I, funded by MCIU/AEI/10.13039/501100011033
and FSE+.  The work of G.G. has also been supported by the predoctoral fellowship FPI-UM R-1006-2021-01. The work of E.S.F. has also been supported by the fellowship FPI-UM R-803/2024.
\appendix
\section{Notation \& Conventions}
\label{sec:Notation}
In this work we adopt the following conventions and notation 
\FloatBarrier
\begin{table}[!ht]
\centering
\renewcommand{\arraystretch}{1.5}
\begin{center}
\begin{tabular}{lcl}
\bf {Index}&&\bf{Definition \& values}\\
$\mu,\nu,\rho,...$&& 10-dimensional curved index\\
$\hat{A},\hat{B},\hat{C},...$&&10-dimensional flat index ($\hat{A}=\{A,a\}$)\\
$A,B,C...$&&Longitudinal flat index $A=0,1$ or $A=\pm$\\
$a ,b ,c ...$&&Transverse flat index $a=2,...,9$
\end{tabular}
\end{center}
\caption{}
\end{table}
\FloatBarrier
We use the notation
\begin{subequations}
\begin{align}
t_{\mu\nu}{}^{A}&=2\partial_{[\mu}\tau_{\nu]}{}^{A}\,,&
z_{\mu\nu}{}^{a}&=2\partial_{[\mu}e_{\nu]}{}^{a}\,,\\
\tau_{\mu\nu}&=\tau_{\mu A}\tau_{\nu}{}^{A}\,,&
\tau^{\mu\nu}&=\tau^{\mu A}\tau^{\nu}{}_{A}\,,\\
h^{\mu\nu}&=e^{\mu a}e^{\nu}{}_{a}\,,&
h_{\mu\nu}&=e_{\mu a}e_{\nu}{}^{a}\,.
\end{align}
\end{subequations}
The flat 10-dimensional metric $\eta_{\hat{A}\hat{B}}$ is Minkowskian with mostly plus signature, i.e. 
\begin{align}
\eta_{\hat{A}\hat{B}}={\rm diag}(-,+,...,+)\,.
\end{align}
The longitudinal flat Levi-Civita symbol is defined by 
\begin{align}
\epsilon_{01}=+1\,.
\end{align}
Given a longitudinal vector, $v_{A}$, we define the lightlike components as
\begin{align}
v_{\pm}&=\frac{1}{\sqrt{2}}(v_{0}\pm v_{1})\,.
\end{align}
This implies $\eta_{+-}=-1$ and $\epsilon_{+-}=-1$\,. Curved indices are turned into flat ones by contracting with the inverse vielbein. For example 
\begin{align}
t_{a b}{}^{A}&=e^{\mu}{}_{a}e^{\nu}{}_{b}t_{\mu\nu}{}^{A}\,.
\end{align}
In this respect, it is important to remark that for NR quantities, curved indices are turned into flat indices only with the inverse and longitudinal NR vielbein. The same procedure carried out for relativistic quantities involves the inverse relativistic vielbein.
\\
We use the following conventions for symmetrization and antisymmetrization
\begin{align}
T_{[a_{1}...a_{n}]}=\frac{1}{n!}\sum\limits_{\sigma\in P(n)}(-)^{\sigma} T_{a_{\sigma(1)}...a_{\sigma(n)}}
\end{align}
for a generic tensor $T$ and generic indices $a_{i}$, where $\sigma$ denotes the permutation. So for example
\begin{align}
T_{[AB]}&=\frac{1}{2}(T_{AB}-T_{BA})\,,
\end{align}
and then we denote the symmetric traceless part as
\begin{align}
T_{\{AB\}}&=\frac{1}{2}(T_{AB}+T_{BA}-\eta_{AB}T^{C}{}_{C})\,.
\end{align}
Furthermore, useful relations are given by
\begin{subequations}
\begin{align}
\epsilon_{A_{1}...A_{k}B_{1}...B_{n}}\epsilon^{A_{1}...A_{k}C_{1}...C_{n}}&=-k!\delta^{C_{1}...C_{n}}_{B_{1}...B_{n}}=-k!n!\delta_{B_{1}}{}^{[C_{1}}\delta_{B_{2}}{}^{C_2}...\delta_{B_{n}}{}^{C_n ]}\,,\\
\partial_{\mu}\tau^{\nu}{}_{A}&=-\tau^{\rho}{}_{A}(\partial_{\mu}\tau_{\rho}{}^{B}\tau^{\nu}{}_{B}+\partial_{\mu}e_{\rho}{}^{b}e^{\nu}{}_{b})\,,\\
\partial_{\mu}e^{\nu}{}_{a}&=-e^{\rho}{}_{a}(\partial_{\mu}\tau_{\rho}{}^{B}\tau^{\nu}{}_{B}+\partial_{\mu}e_{\rho}{}^{b}e^{\nu}{}_{b})\,,\\\partial_{\mu}\mathbf{e}&=\mathbf{e}(\tau^{\nu}{}_{A}\partial_{\mu}\tau_{\nu}{}^{A}+e^{\nu}{}_{a}\partial_{\mu}e_{\nu}{}^{a})\,,
\end{align}
\end{subequations}
where
\begin{align}
\mathbf{e} =\det(\tau_{\mu}{}^{A}\,,e_{\mu}{}^{a})&=\sqrt{-\det(\tau_{\mu\nu}+h_{\mu\nu})} \,.
\end{align}

\subsection{Language of Differential Forms}\label{sec:diffform}
We adopt the following conventions for differential forms
\begin{align}
A_{(n)}=\frac{1}{n!}A_{\mu_{1}...\mu_{n}}dx^{\mu_{1}}\wedge ... \wedge dx^{\mu_{n}}\,,
\end{align}
where the notation $A_{(n)}$ is used for $n$-form. The component of $A\wedge B$ is defined by
\begin{align}
A_{(n)}\wedge B_{(m)}&=\frac{1}{(n+m)!}(A\wedge B)_{\mu_{1}...\mu_{m+n}}\, dx^{\mu_{1}}\wedge...\wedge dx^{\mu_{m+n}}
\end{align}
thus it reads
\begin{align}
(A_{(n)}\wedge B_{(m)})_{\mu_{1}...\mu_{m+n}}=\frac{(n+m)!}{n!m!}A_{[\mu_{1}...\mu_{n}}B_{\mu_{n+1}...\mu_{m+n}]}\,.
\end{align}
This implies, for example
\begin{align}
H_{\mu\nu\rho}=3\partial_{[\mu}B_{\nu\rho]}\,.
\end{align}
Furthermore we have, considering an $n$ and an $m$ form
\begin{align}
A_{(n)}\wedge B_{(m)}=\frac{1}{n!m!}A_{\mu_{1}...\mu_{n}}B_{\mu_{n+1}...\mu_{m+n}}dx^{\mu_{1}}\wedge...\wedge dx^{\mu_{m+n}}\,.
\end{align}
We also define the product of two $n$-forms as
\begin{align}
\label{eq:DotFormsProduct2}
A_{(n)}\cdot B_{(n)}=\frac{1}{n!}A_{\mu_{1}...\mu_{n}}B^{\mu_{1}...\mu_{n}}\,.
\end{align}
The Hodge star operator in 10 dimensions is defined by
\begin{align}
(\star A_{(n)})_{\mu_{1}...\mu_{10-n}}&=\frac{\sqrt{|g|}}{n!}\epsilon_{\mu_{1}...\mu_{10-n}\nu_{1}...\nu_{n}}A^{\nu_{1}...\nu_{n}}\,,
\end{align}
where $g$ denotes the determinant of the metric and
$\epsilon_{\mu_1\ldots\mu_{10}}$ is the numerical
Levi-Civita symbol, with $\epsilon_{01\ldots9}=+1$, which transforms as a tensor density of weight $-1$.

\subsection{The Geometry}
\label{sec:Geometry}
We define the connection by 
\begin{align}
\GammaNR_{\mu\nu}^{\rho}&=\frac{1}{2}h^{\rho\xi}(\partial_{\mu}h_{\nu\xi}+\partial_{\nu}h_{\mu\xi}-\partial_{\xi}h_{\mu\nu})+\tau^{\rho}{}_{A}\partial_{\mu}\tau_{\nu}{}^{A}\,.
\end{align}
It satisfies
\begin{align}
\nablaNR_{\mu}\tau_{\nu\rho}&=\nablaNR_{\mu}\tau_{\nu}{}^{A}=0\,,&\nablaNR_{\mu}h^{\nu\rho}&=0\,,
\label{eq: connection 1}
\end{align}
and 
\begin{align}
e^{\nu}{}_{a}\nablaNR_{\mu}e_{\nu}{}^{a}&=0\,.
\label{eq: connection 2}
\end{align}
Then note that 
\begin{align}
\partial_{\mu}\detE\neq \nablaNR_{\mu}\mathbf{e}=0\,.
\label{eq: connection 3}
\end{align}
We have also
\begin{subequations}
\begin{align}
\nablaNR_{\mu}\tau^{\nu}{}_{A}&=-\frac{1}{2}e^{\nu a}z_{\mu Aa}-\frac{1}{2}e^{\nu a}e_{\mu}{}^{b}z_{aAb}\,,\\
\nablaNR_{\mu}e^{\nu}{}_{a}&=e^{\nu b}z_{\mu[ba]}+\frac{1}{2}e^{\nu b}e_{\mu}{}^{d}z_{abd}\,.
\end{align}
\label{eq: connection 4}
\end{subequations}
Using the connection above, we define the NR Ricci tensor

\begin{align}
\RicNR_{\mu\nu}&=\partial_{\rho}\GammaNR^{\rho}_{\nu\mu}-\partial_{\nu}\GammaNR^{\rho}_{\rho\mu}+\GammaNR^{\rho}_{\rho\lambda}\,\GammaNR^{\lambda}_{\nu\mu}-\GammaNR^{\rho}_{\nu\lambda}\,\GammaNR^{\lambda}_{\rho\mu} \,.
\end{align}

\section{Non-Relativistic T-Duality Rules}
\label{sec:Buscher}
NR T-duality maps relativistic solutions with a null isometry direction to NR configurations with a spacelike longitudinal isometry. In this appendix, we denote with $y$ the isometry direction in the NR configuration and with $x$ the null isometry direction in the relativistic theory. Moreover, we restrict to the case $G_{(0)}=r_{(0)}=0$. 

The  NR T-duality rules can be obtained from the NR limit of the relativistic Buscher rules \cite{Bergshoeff_2019}, which  are given by
\begin{subequations}
\label{eq: Buscher_rules}
\begin{align}
\tilde{g}_{\mu\nu}&=g_{\mu\nu}-\frac{(g_{\mu y}g_{\nu y} -B_{\mu y}B_{\nu y})}{g_{yy}}\,,\\
    \tilde{B}_{\mu\nu}&=B_{\mu\nu}+\frac{2}{g_{yy}}g_{y[\mu}{}B_{\nu]y}\,,\\
\tilde{g}_{xx}&=\frac{1}{g_{yy}}\,,\\
    \tilde{B}_{\mu x}&=\frac{g_{\mu y}}{g_{yy}}\,,\\
\tilde{g}_{\mu x}&=\frac{B_{\mu y}}{g_{yy}}\,,\\
    \tilde{\Phi}&=\Phi-\frac{1}{2}\ln |g_{yy}|\,,\\
\tilde{C}_{\mu_{1}...\mu_{2n+1}}&=(-)^{2n+1}C_{\mu_{1}...\mu_{2n+1}y}-(2n+1)B_{y[\mu_{1}}C_{\mu_{2}...\mu_{2n+1}]}+\nonumber\\
&+\frac{(-)^{2n+1}2n(2n+1)}{g_{yy}}B_{y[\mu_{1}}g_{\mu_{2}|y|}C_{\mu_{3}...\mu_{2n+1}]y}\,,\\
    \tilde{C}_{\mu_{1}...\mu_{2n}x}&=(-)^{2n}C_{\mu_{1}...\mu_{2n}}+\frac{2n}{g_{yy}}g_{y[\mu_{1}}C_{\mu_{2}...\mu_{2n}]y}\,.
\end{align}
\end{subequations}
We now substitute the NR ansatz given in \autoref{eq:ansatze} into the previous expressions and assume a spacelike longitudinal isometry direction, i.e. we set
\begin{align}
\tau_{y}{}^{0}&=0\,,&\tau_{y}{}^{1}\equiv\tau_{y}&\neq 0\,,&e_{y}{}^{a}&=0\,.
\end{align}
The limit $\cc{} \to \infty$ gives the NR T-duality rules \cite{Bergshoeff:2018yvt, Bergshoeff_2019, Gomis:2020izd, Ebert:2021mfu}
\begin{subequations}
\begin{align}
\tilde{g}_{\mu\nu}&=h_{\mu\nu}+\frac{2}{\tau_{y}}\tau_{(\mu}{}^{0}b_{\nu )y}\,,\\
\tilde{B}_{\mu\nu}&=b_{\mu\nu}+\frac{2}{\tau_{y}}\tau_{[\mu}{}^{1}b_{\nu]y}\,,\\
\tilde{g}_{xx}&=0\,,\\
\tilde{B}_{\mu x}&=\frac{\tau_{\mu}{}^{1}}{\tau_{y}}\,,\\
\tilde{g}_{\mu x}&=\frac{\tau_{\mu}{}^{0}}{\tau_{y}}\,,\\
\tilde{\Phi}&=\phi-\ln |\tau_{y}|\,,\\
\tilde{C}_{\mu_{1}...\mu_{2n+1}}&=(-)^{2n+1}k_{\mu_{1}...\mu_{2n+1}y}-(2n+1)b_{y[\mu_{1}}k_{\mu_{2}...\mu_{2n+1}]}+\nonumber\\
&+\frac{(-)^{2n+1}2n(2n+1)}{\tau_{y}}b_{y[\mu_{1}}\tau_{\mu_{2}}{}^{1}k_{\mu_{3}...\mu_{2n+1}]y}\,,\\
\nonumber\\
\tilde{C}_{\mu_{1}...\mu_{2n}x}&=(-)^{2n}k_{\mu_{1}...\mu_{2n}}+\frac{2n}{\tau_{y}}\tau_{[\mu_{1}}{}^{1}k_{\mu_{2}...\mu_{2n}]y}\,.
\end{align}
\end{subequations}
The inverse rules, see \cite{Bergshoeff:2022pzk}, are given in terms of the relativistic
vielbein $\tilde{E}_{\mu}{}^{\hat{A}}$ in light-cone coordinates.  We use local Lorentz transformations to set $\tilde{E}_{x}{}^{+}=1$ and $\tilde{E}_{x}{}^{-}=\tilde{E}_{x}{}^{a}=0$. Using
$\eta_{+-}=-1$ and fixing $\tau_{y}=1$, they read
\begin{subequations}
\begin{align}
\phi&=\tilde{\Phi}\,,\\
e_{\mu}{}^{a}&=\tilde{E}_{\mu}{}^{a}\,,\\
\tau_{\mu}{}^{0}&=-\tilde{E}_{\mu}{}^{-}\,,\\
b_{\mu y}&=\tilde{E}_{\mu}{}^{+}\,,\\
\tau_{\mu}{}^{1}&=\tilde{B}_{\mu x}\,,\\
b_{\mu\nu}&=\tilde{B}_{\mu\nu}+2\tilde{B}_{x[\mu}\tilde{E}_{\nu]}{}^{+}\,,\\
k_{\mu_{1}...\mu_{2n}}&=(-)^{2n}\tilde{C}_{\mu_{1}...\mu_{2n}x}-2n\tilde{B}_{x[\mu_{1}}\tilde{C}_{\mu_{2}...\mu_{2n}]}+\nonumber\\
&+(-)^{2n}2n(2n-1)\tilde{B}_{x[\mu_{1}}\tilde{E}_{\mu_{2}}{}^{+}\tilde{C}_{\mu_{3}...\mu_{2n}]x}\,,\\
\nonumber\\
k_{\mu_{1}...\mu_{2n+1}y}&=(-)^{2n+1}\tilde{C}_{\mu_{1}...\mu_{2n+1}}+(2n+1)\tilde{E}_{[\mu_{1}}{}^{+}\tilde{C}_{\mu_{2}...\mu_{2n+1}]x}\,.
\end{align}\label{eq:Tduality}
\end{subequations}

\section{Gauss Law and the Dual NSNS 7-Form}
\label{sec:electric displacement}

In the NR type II theories, $h_{(3)}$ transforms under boosts. In particular, its
transverse components mix with the transverse torsion,
\begin{align}
    \delta t_{abA}=0\,, \qquad
    \delta h_{abc}=3\epsilon^{AB}\lambda_{A[a}t_{bc]B}\,,
    \label{eq: boost h}
\end{align}
so that, when the latter is non-zero, the condition $h_{abc}=0$ depends on the
frame and does not imply the absence of electric flux. This is precisely the situation in
\autoref{sec:f1d0d8}, where a non-vanishing Romans mass enforces $t_{ab}{}^{0}\neq0$. 

To investigate the actual electric flux associated with $b_{(2)}$, we define the following boost invariant quantity
\begin{align}
\mathcal{X}^{\rho\mu\nu}\equiv\mathbf{e}\,e^{-2\phi}X^{\rho\mu\nu}\,, \qquad
    X^{\rho\mu\nu}\equiv e^{\rho}{}_{a}e^{\mu}{}_{b}e^{\nu}{}_{c} h^{abc}
    -3\epsilon^{AB}\tau^{[\rho}{}_{A}e^{\mu}{}_{a}e^{\nu]}{}_{b}t^{ab}{}_{B}\,.
    \label{eq: displacement}
\end{align}
Interestingly, its divergence $\partial_{\rho}\mathcal{X}^{\rho\mu \nu}$ follows from the variation of the NSNS sector of the NR type II action \autoref{eq:NRaction}.

Let us remember from \autoref{subsec:Multiplet} that the equations
$\accentset{(+2)}{[P_-]}$,
$\accentset{(+1)}{[V_-]}_{Aa}$ and
$\accentset{(0)}{[B]}_{ab}$
transform among themselves under Galilean boosts. Specifically, the three of them can be identified as the longitudinal, mixed and transverse projections of the $\accentset{(0)}{[B]}^{\mu\nu}$ equation of motion:
\begin{align}
    \accentset{(0)}{[B]}^{\mu\nu}
    =
    -\frac{1}{2}\epsilon^{AB}
    \tau^\mu{}_A\tau^\nu{}_B
    \accentset{(+2)}{[P_-]}
    -2\epsilon^{AB}
    \tau^{[\mu}{}_A e^{\nu]a}{}
    \accentset{(+1)}{[V_-]}_{Ba}
    +e^{\mu\, a} e^{\nu\, b}
    \accentset{(0)}{[B]}_{ab}\,.
    \label{eq: invariant B}
\end{align}
 Moreover, we can split \autoref{eq: invariant B} into  the contributions of each sector
\begin{align}
    \accentset{(0)}{[B]}^{\mu\nu}\equiv  \left.\accentset{(0)}{[B]}^{\mu\nu}\right|_{\rm NSNS} + \left.\accentset{(0)}{[B]}^{\mu\nu}\right|_{\rm RR},
\label{eq: B decomposition}
\end{align}
which off shell satisfy $\delta\left.\accentset{(0)}{[B]}^{\mu\nu}\right|_{\rm NSNS}=\delta\left.\accentset{(0)}{[B]}^{\mu\nu}\right|_{\rm RR}=0$ under boosts, as follows from 
\autoref{eq: Lorentz transformations} and \autoref{eq: multiplet structure}.

Let us now show that, off shell,
\begin{align}
\partial_{\rho}\mathcal{X}^{\rho\mu\nu}
    =\mathbf{e}\,e^{-2\phi}\left. \accentset{(0)}{[B]}^{\mu\nu}\right|_{\rm NSNS}\,.
    \label{eq: divergence X}
\end{align}
In terms of the connection defined in \autoref{sec:Geometry}, the divergence reads
\begin{align}
    D^{\mu\nu}\equiv{}&\mathbf{e}^{-1}e^{2\phi}\partial_{\rho}\mathcal{X}^{\rho\mu\nu}
    \nonumber\\
    ={}&\accentset{(nr)}{\nabla}_{\rho}X^{\rho\mu\nu}
    +(\tau^{\sigma}{}_{A}t_{\rho\sigma}{}^{A}-2\partial_{\rho}\phi)X^{\rho\mu\nu}
    \\
    &-\frac{1}{2}\tau^{\mu}{}_{A}t_{\rho\sigma}{}^{A}X^{\rho\sigma\nu}
    -\frac{1}{2}\tau^{\nu}{}_{A}t_{\rho\sigma}{}^{A}X^{\rho\mu\sigma}\,.\nonumber
\end{align}
Using \autoref{eq: connection 1} and \autoref{eq: connection 4},
its flat components are
\begin{subequations}
\begin{align}
    2D^{01}&=\left.\accentset{(+2)}{[P_-]}\right|_{\rm NSNS}\,,\\
    -\epsilon_{AB}D^{B}{}_{a}
    &=\left.\accentset{(+1)}{[V_-]}_{Aa}\right|_{\rm NSNS}\,,\\
    D_{ab}&=\left.\accentset{(0)}{[B]}_{ab}\right|_{\rm NSNS}\,,
\end{align}
\end{subequations}
which are precisely those of $\left. \accentset{(0)}{[B]}^{\mu\nu}\right|_{\rm NSNS}$ in \autoref{eq: invariant B}. This establishes the off shell identity \autoref{eq: divergence X}. Imposing now the equation of motion $\accentset{(0)}{[B]}^{\mu\nu}=0$, we obtain
\begin{align}
    \partial_\rho\mathcal{X}^{\rho\mu\nu}
    =-\mathbf{e}\,e^{-2\phi}\left. \accentset{(0)}{[B]}^{\mu\nu}\right|_{\rm RR}\,.
    \label{eq:maxwell}
\end{align}
To express \autoref{eq:maxwell} in the language of differential forms, we introduce the 7-form $\mathcal D_{(7)}$ and the 8-form $J^{\rm RR}_{(8)}$,
\begin{align}
    \mathcal D_{\mu_1\ldots\mu_7}
    &\equiv\frac{1}{3!}
    \epsilon_{\rho\sigma\lambda\mu_1\ldots\mu_7}
    \mathcal X^{\rho\sigma\lambda}\,,\nonumber\\
    J^{\rm RR}_{\mu_1\ldots\mu_8}
    &\equiv-\frac12\mathbf e\,e^{-2\phi}
    \epsilon_{\rho\sigma\mu_1\ldots\mu_8}
    \left.\accentset{(0)}{[B]}^{\rho\sigma}\right|_{\rm RR}\,,
    \label{eq:DJ}
\end{align}
where $\epsilon_{\mu_1\ldots\mu_{10}}=45\,  \mathbf{e}^{-1}\tau_{[\mu_{1}}{}^{A}\tau_{\mu_{2}}{}^{B}e_{\mu_{3}}{}^{a_1}\ldots e_{\mu_{10}]}{}^{a_8}\epsilon_{ABa_{1}\ldots a_{8}}$ is the 10D Levi-Civita symbol (see also \autoref{eq:levicivitaNR}).
Using Schouten's identity and the fact that
$\partial_\rho\epsilon_{\mu_1\ldots\mu_{10}}=0$,
we obtain
\begin{align}
    8\, \partial_{[\mu_1}
    \mathcal D_{\mu_2\ldots\mu_8]}
    &=8\, \partial_{[\mu_1}\left(
    \frac{1}{3!}
    \epsilon_{|\rho\sigma\lambda|\mu_2\ldots\mu_8]}
    \mathcal X^{\rho\sigma\lambda}
    \right)\nonumber\\
    &=\frac{1}{2}
    \epsilon_{\mu\nu\mu_1\ldots\mu_8}
    \partial_\rho\mathcal X^{\rho\mu\nu}\,.
\end{align}
Consequently, upon transforming the RR contributions into curved indices and using the duality relations \autoref{eq:dualityrel}, our \autoref{eq:maxwell} takes the form of a
Gauss law,
\begin{align}
    d\mathcal D_{(7)}
    &=J^{\rm RR}_{(8)}\,,
    &
    J^{\rm RR}_{(8)}
    &=
    \frac{w}{2}
\sum_{n=0}^{4}
(-1)^{[n]}\,
r_{(2n)}\wedge r_{(8-2n)} \,,
    \label{eq:Gauss law}
\end{align}
where the sum runs over integers for type IIA and half-integers for type IIB.
The nilpotency of the exterior derivative then implies that the RR current is closed on shell,
$dJ^{\rm RR}_{(8)}=0$.

We have thus shown that the equations of motion
$\accentset{(+2)}{[P_-]}$,
$\accentset{(+1)}{[V_-]}_{Aa}$ and
$\accentset{(0)}{[B]}_{ab}$
can be combined into a single Gauss law for the boost invariant
electric flux of the Kalb-Ramond field.
A remarkable feature of the NR type II theory is that both $h_{abc}$
and $t_{ab}{}^A$ contribute to this flux.
Consequently, a non-vanishing electric NSNS flux can be supported
entirely by transverse torsion, even in a Galilean frame in which
$h_{(3)}=0$.

\newpage
\bibliography{bibliography}{}

\end{document}